\documentclass[%
reprint,
amsmath,amssymb,
aps,
prb,
]{revtex4-2}
\DeclareUnicodeCharacter{03C6}{\ensuremath{\varphi}}
\usepackage{graphicx}
\usepackage{dcolumn}%
\usepackage[percent]{overpic}
\usepackage{bm}%
\usepackage[english]{babel}
\addto\captionsenglish{}
\usepackage{microtype}
\usepackage{ragged2e}

\usepackage{xcolor}
\usepackage{tikz}
\usepackage[hidelinks]{hyperref}

\newcommand{\panelimg}[2]{%
	\begin{tikzpicture}[baseline=(image.south)]
		\node[
		inner sep=0pt,
		outer sep=0pt
		] (image) {%
			#1%
		};

		\node[
		anchor=north west,
		inner sep=0pt,
		outer sep=0pt,
		text=white,
		font=\scriptsize\sffamily\bfseries
		] at ([xshift=17pt,yshift=-10pt]image.north west) {(#2)};
	\end{tikzpicture}%
}

\newcommand{\insidepanel}[4]{%
	\begin{tikzpicture}[baseline=(panel.south)]
		\node[inner sep=0pt,outer sep=0pt] (panel) {#1};
		\node[anchor=north west,inner sep=1pt,outer sep=0pt,
		font=\small\bfseries] at ([xshift=#3,yshift=-#4]panel.north west) {(#2)};
	\end{tikzpicture}%
}

\begin{document}

	\title{Criticality and magnetic excitations in the three-dimensional cubic-block Heisenberg model}

	\author{Lijia Zheng}
	\author{Han-Qing Wu}
	\email{wuhanq3@mail.sysu.edu.cn}
	\author{Dao-Xin Yao}
	\email{yaodaox@mail.sysu.edu.cn}

	\affiliation{
		Institute of Neutron Science and Technology,\\
		Guangdong Provincial Key Laboratory of Magnetoelectric Physics and Devices, School of Physics, Sun Yat-sen University, Guangzhou 510275, China
	}

	\date{\today}

	\begin{abstract}
How local cluster excitations evolve into collective magnetic modes is a central question in spatially modulated quantum magnets.
To address this question, we investigate the spin-$1/2$ Heisenberg model on a three-dimensional simple-cubic lattice partitioned into eight-site cubic blocks, using large-scale stochastic series expansion quantum Monte Carlo (QMC) simulations, stochastic analytic continuation, self-consistent spin-wave theory, and exact diagonalization of an isolated cube.
By tuning the ratio of inter- to intra-cube exchange, we identify a continuous quantum phase transition at $g_c=0.17607(5)$ between a gapped cube-singlet phase and a N\'{e}el-ordered phase.
Finite-size scaling yields an effective correlation-length exponent $\nu=0.505(9)$, consistent with the mean-field value expected for $(3+1)$-dimensional $O(3)$ criticality.
The dynamical spectra further reveal that, as the inter-cube coupling decreases, the collective low-energy modes become increasingly separated from the weakly dispersive cube-related excitations.
In the N\'{e}el-ordered phase, self-consistent spin-wave theory captures the low-energy magnon dispersions.
In the cube-singlet phase, we compare the triplon dispersions calculated to first order in the inter-cube exchange with the QMC spectra.
Near the quantum critical point on the ordered side, the thermal response shows that the N\'{e}el temperature lies well below a broad specific-heat maximum governed primarily by intra-cube correlations.
These features progressively overlap as the coupling increases toward the uniform limit.
These results connect the internal excitation structure of three-dimensional spin clusters with collective magnetic dynamics and thermal ordering and provide a basis for future cold-atom experiments on three-dimensional quantum magnets in optical lattices.
	\end{abstract}

	\maketitle

	\section{Introduction}

Investigations of quantum phase transitions and magnetic excitations have long focused on one- and two-dimensional systems. In these low dimensions, strong quantum fluctuations give rise to a wealth of exotic phenomena, including quantum spin liquids, deconfined criticality, and valence-bond solids, making one- and two-dimensional quantum magnets the central stage of theoretical and numerical efforts~\cite{RevModPhys.69.315,sachdev1999,Giamarchi2003,Lake2005,Stone2006}. By contrast, three-dimensional systems are often viewed as weakly fluctuating and largely classical. Nevertheless, the immense computational cost of controlled large-scale simulations has left systematic studies of the ground-state criticality, excitation spectra, and quantum critical regime of three-dimensional quantum spin models conspicuously scarce. Although important progress has been made on static critical properties and universal scaling relations in several three-dimensional dimerized antiferromagnets~\cite{PhysRevB.85.020409,PhysRevB.92.214401,PhysRevB.97.094405,PhysRevB.101.054420}, their quantum critical scaling and, in particular, their dynamical magnetic excitations remain much less explored.

This situation has changed dramatically with rapid progress in cold-atom quantum simulation. In Mott-insulating optical lattices, virtual tunneling generates superexchange and provides a direct route to effective Heisenberg interactions. Coherent superexchange has been observed and controlled experimentally, and subsequent experiments have explored nonequilibrium spin dynamics and spin transport in Heisenberg magnets, including systems with tunable XXZ anisotropy~\cite{Trotzky2008Science,PhysRevLett.113.147205,Jepsen2020Nature}. Optical superlattices have also enabled the preparation and probing of plaquette resonating-valence-bond states and the engineering of bond-selective spin couplings, providing particularly relevant ingredients for spatially modulated cluster magnets~\cite{PhysRevLett.108.205301,PhysRevLett.134.053402}. In three dimensions, the recent observation of an antiferromagnetic phase transition in a half-filled Fermi--Hubbard optical lattice provides an important experimental precedent, because its low-energy spin sector in the strong-coupling regime is governed by antiferromagnetic Heisenberg superexchange~\cite{Shao2024Nature}. For the same half-filled three-dimensional Hubbard model, Song, Deng, and He used finite-temperature auxiliary-field quantum Monte Carlo simulations to determine the N\'{e}el temperature as a function of interaction strength~\cite{PhysRevB.111.035123}. Together, these developments bring idealized quantum spin models closer to controlled experimental realization, while the resulting platforms offer clean and highly tunable settings largely free from material-specific complications such as chemical disorder and uncontrolled additional interactions~\cite{Gross2017}.

Previous theoretical studies on low-dimensional spatially modulated quantum Heisenberg models have uncovered a rich variety of exotic magnetic excitations, such as triplons in dimerized systems and doublons or quartons in trimerized systems~\cite{chang2024magnon,Cheng2022}. In two-dimensional cases, bond modulation has been shown to strongly reconstruct both the magnetic phase diagram and the excitation spectrum~\cite{PhysRevB.111.104426}. A common feature of these models is the tunability of intra- and inter-unit-cell spin interactions, which enables the realization of new types of quantum excitations. A natural and key generalization is to extend this approach to three dimensions, where one can study 3D block excitations and their phase-transition criticality.

The isolated spin-$1/2$ Heisenberg cube has a long history of theoretical study. Early and subsequent works established its energy spectrum, low-lying eigenstates, and thermodynamic properties using exact, dimer-covering, and symmetry-based approaches~\cite{PhysRev.126.1664,iske1987elementary,MOUSTANIS199465,strevcka2014magnetization}. More recently, the complete closed-form energy spectrum has also been derived using spin and point-group projectors~\cite{magnetism4030013}. These studies, however, primarily concern the isolated finite cluster. They do not address how the internal cube states evolve into collective excitations and long-range magnetic order in a thermodynamic three-dimensional lattice of periodically coupled cubes.

In this paper, we investigate the cubic-block Heisenberg model on a three-dimensional simple-cubic lattice, which features the simplest spatial two-period modulation, realized by grouping eight sites arranged in a $2\times2\times2$ block. The Heisenberg model defined on this lattice contains only two exchange couplings: a nearest-neighbor interaction $J_1$ inside each cubic block, and an inter-unit coupling $J_2$ linking adjacent cubes. The entire lattice is completely free of geometric frustration and interaction frustration, making it ideally suited for large-scale quantum Monte Carlo (QMC) simulations. We use stochastic series expansion quantum Monte Carlo combined with stochastic analytic continuation, self-consistent spin-wave theory, and exact diagonalization of an isolated cube to characterize the quantum and thermal transitions and the evolution of magnetic excitation spectra between the isolated-cube and uniform-lattice limits. By tuning the dimensionless parameter $g=J_2/J_1$, the system can be driven continuously from a long-range antiferromagnetic ground state to a quantum paramagnet. According to the quantum-classical mapping, a three-dimensional Heisenberg system with dynamical exponent $z=1$ should display a ground-state quantum phase transition in the $(3+1)=4$-dimensional $O(3)$ universality class, while its finite-temperature transition is expected to fall back into the three-dimensional classical $O(3)$ universality class~\cite{PhysRevB.85.020409,PhysRevB.92.214401,PhysRevB.97.094405,PhysRevB.101.054420,PhysRevLett.118.147206,PhysRevLett.118.147207,PhysRevB.96.174414}. This model therefore offers a pristine theoretical platform for studying the crossover from quantum to thermal critical behavior. The resulting comprehensive QMC data establish a numerical foundation that can directly inform and guide ongoing cold-atom experiments on three-dimensional quantum magnets.

The remainder of this paper is organized as follows. In Sec.~II, we introduce the cubic-block Heisenberg model, define the relevant observables, and describe the numerical and analytical methods used in this work, including stochastic series expansion quantum Monte Carlo, stochastic analytic continuation, and self-consistent spin-wave theory. In Sec.~\ref{sec:results}, we present the simulation results and data analysis. In Sec.~\ref{sec:conclusions}, we summarize our main findings and discuss possible future directions.

	\section{Model, methods, and definitions}

	\subsection{\label{sec:model}Model Hamiltonian}

	\begin{figure}[t]
		\centering

		\noindent
		\begin{minipage}[t]{0.42\columnwidth}
			\vspace{0pt}
			\centering
			\insidepanel{\includegraphics[width=\linewidth, trim=145bp 45bp 115bp 25bp, clip]{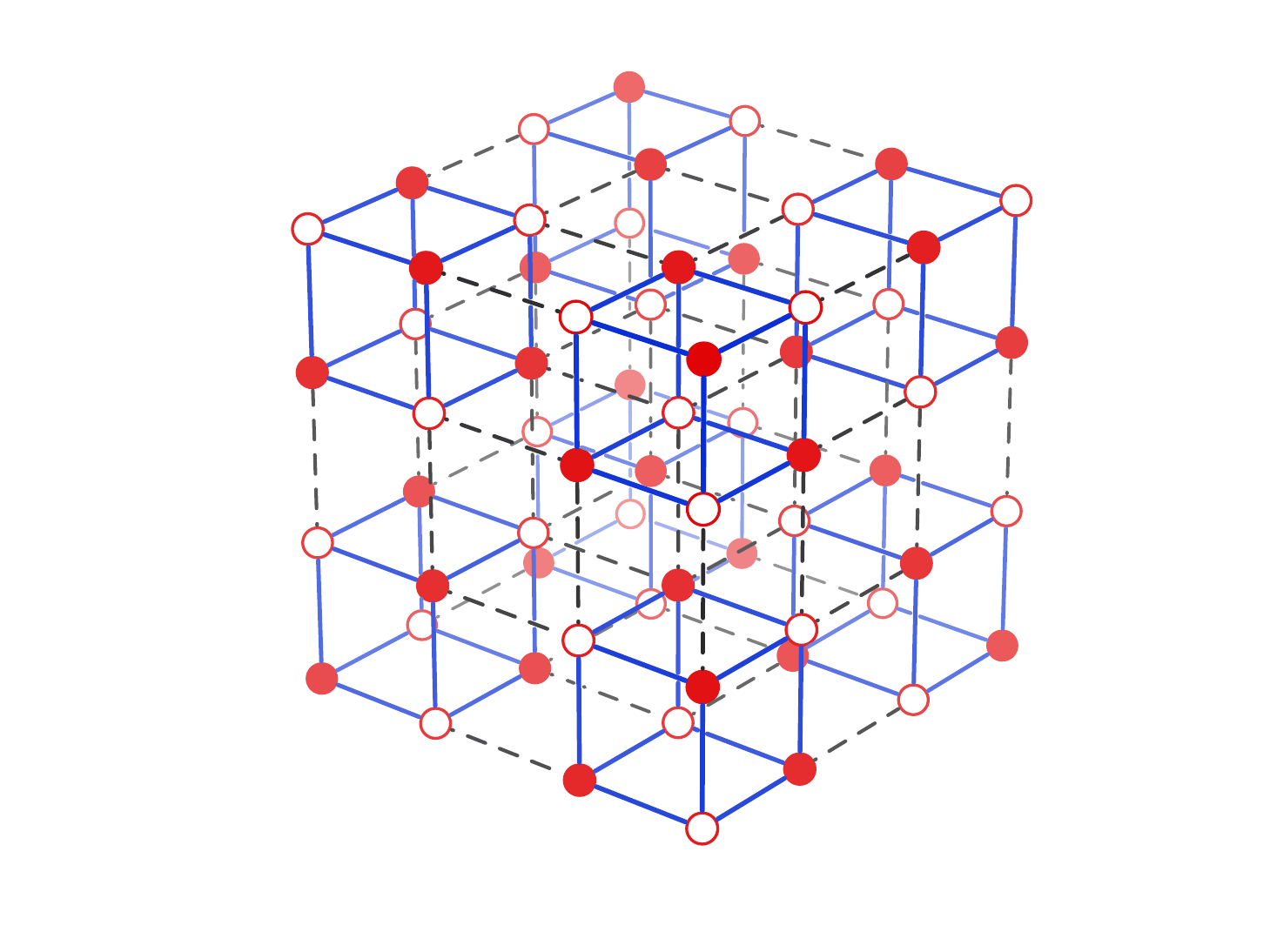}}{a}{3pt}{3pt}
		\end{minipage}%
		\hfill
		\begin{minipage}[t]{0.55\columnwidth}
			\vspace{0pt}
			\centering
			\insidepanel{\includegraphics[width=\linewidth]{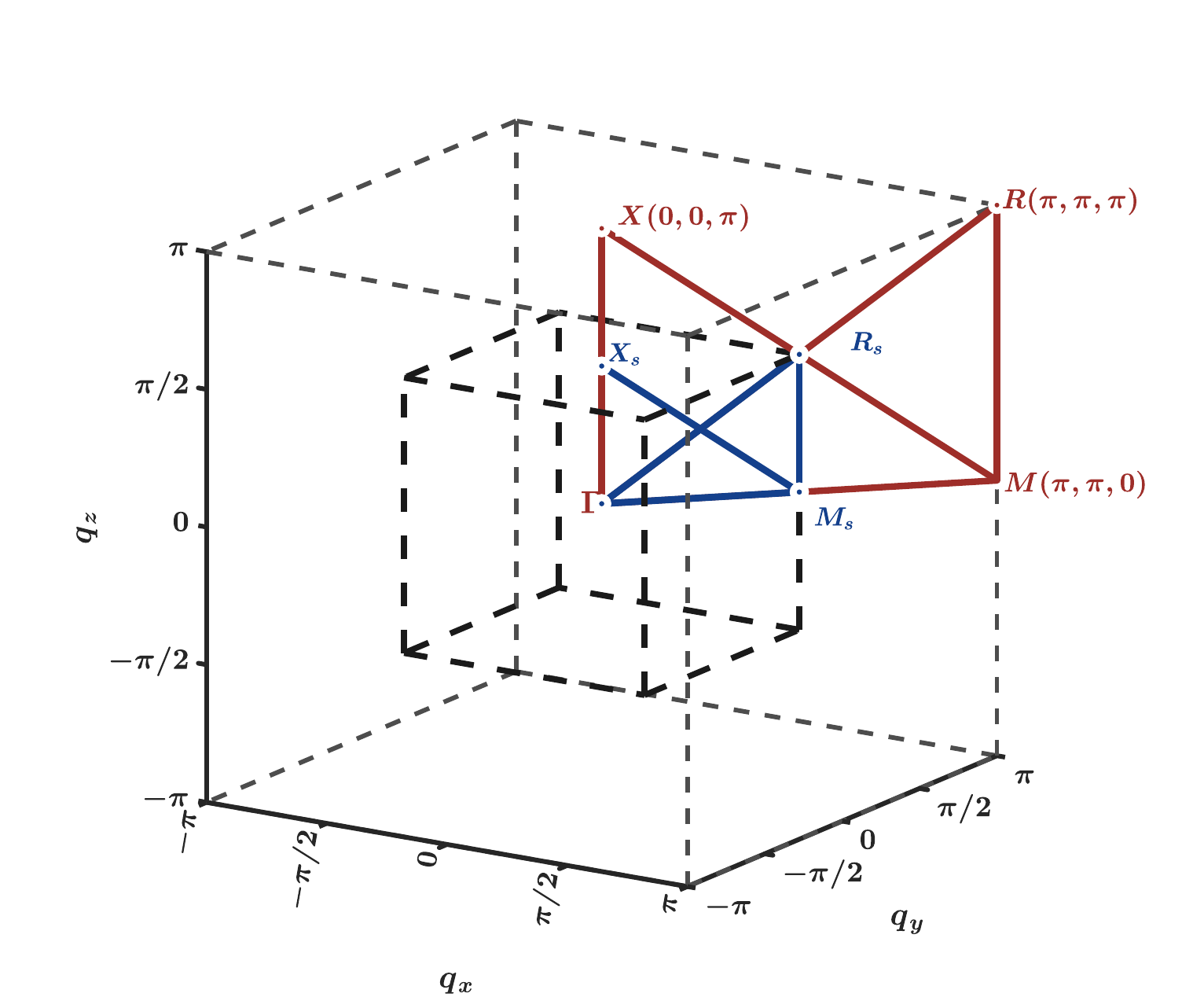}}{b}{3pt}{3pt}
		\end{minipage}
		\par\vspace{0.10cm}

		\begin{overpic}[width=0.96\columnwidth]{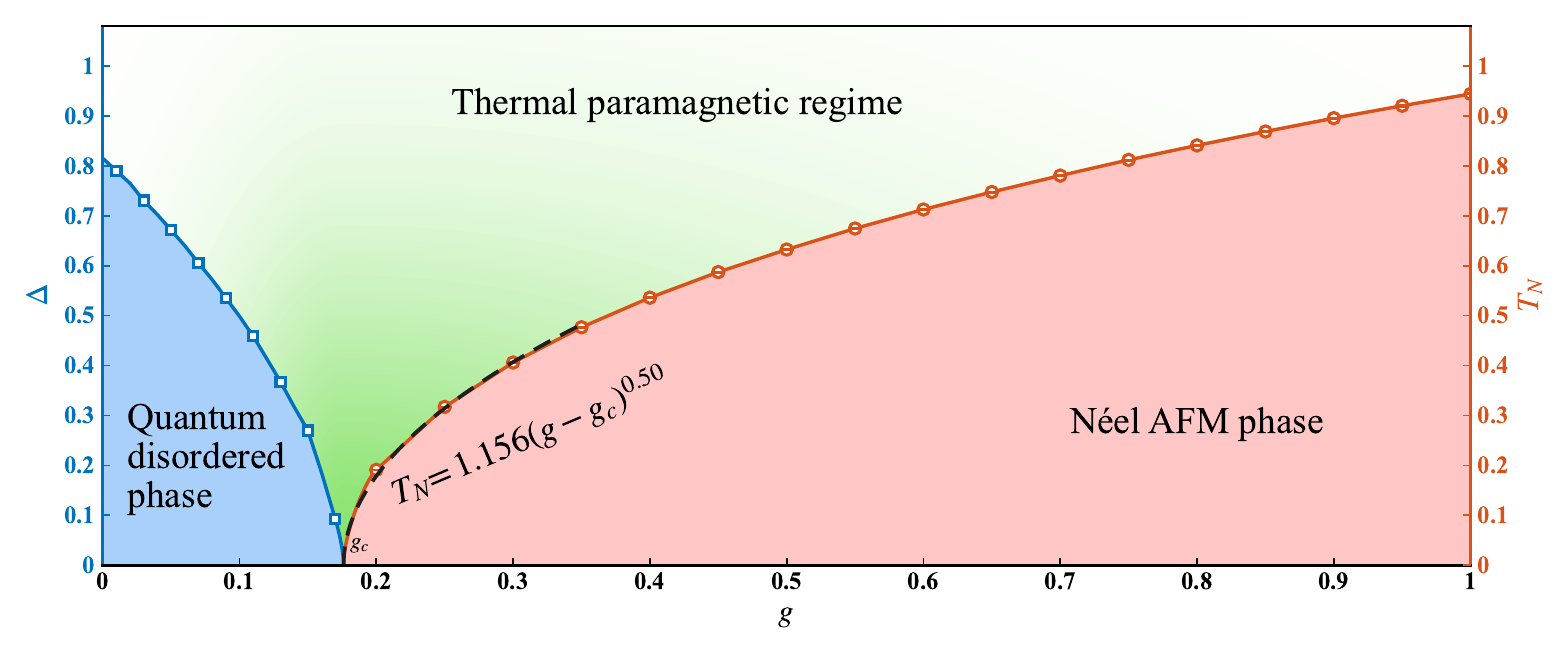}
			\put(10,37){\makebox(0,0)[lt]{\small\bfseries (c)}}
		\end{overpic}

		\caption{
			(a) Schematic illustration of the three-dimensional cubic-block Heisenberg model. The solid blue bonds denote the intra-unit-cell
			coupling $J_1$, while the dashed black bonds denote the inter-unit-cell
			coupling $J_2$. Solid and hollow circles represent spin-up and
			spin-down states, respectively, in the N\'{e}el antiferromagnetic (AFM) phase.
			(b) Brillouin zones of the underlying simple-cubic lattice (outer
			box) and the $2\times2\times2$ cubic unit cell (inner box).
			The red and blue paths connect high-symmetry points of the
			outer and inner zones, respectively. The subscript $\mathrm{s}$
			labels points of the smaller zone. We present the dynamical
			structure factor along the red path, using the microscopic
			spin coordinates.
			(c) Spin gap $\Delta$ and N\'{e}el temperature $T_N$
			as functions of $g=J_2/J_1$. Both quantities are expressed in
			units of $J_1$. The gap is the lowest magnetic
			excitation energy at the antiferromagnetic wave vector
			$R=(\pi,\pi,\pi)$. The solid curves are guides to the eye and meet at zero at the thermodynamic critical coupling $g_c$. On the ordered side near $g_c$, the N\'{e}el temperatures
			follow the leading square-root dependence indicated by the
			dashed guide, $T_N=A(g-g_c)^{1/2}$
			\cite{Sachdev2011,PhysRevB.92.214401}. The amplitude is
			shown in the panel. Where the temperature error bars are
			not visible, they are smaller than the symbols.
		}
		\label{fig:model}
	\end{figure}

We consider the spin-$1/2$ Heisenberg model on a three-dimensional bipartite cubic-block lattice, shown in Fig.~\ref{fig:model}(a). Each cubic unit cell contains $2\times 2\times 2=8$ spin-$1/2$ moments at the vertices of a cube. Under periodic boundary conditions, each simulated finite lattice of even linear size $L$ comprises $(L/2)^3$ cubic unit cells, totaling $N=L^3$ sites.

	The Heisenberg model defined on the cubic-block lattice is given by
	\begin{equation}
		H =
		J_1 \sum_{\langle i j \rangle}
		\mathbf{S}_i \cdot \mathbf{S}_j
		+
		J_2\sum_{\langle i' j' \rangle}
		\mathbf{S}_{i'} \cdot \mathbf{S}_{j'} ,
		\label{eq:model_hamiltonian}
	\end{equation}
	where $\mathbf{S}_i$ denotes a spin-$1/2$ operator. The first summation
	$\langle i j \rangle$ runs over nearest-neighbor bonds inside the same cubic
	unit cell, with antiferromagnetic coupling strength $J_1>0$. The second
	summation $\langle i' j' \rangle$ runs over nearest-neighbor bonds connecting
	different cubic unit cells, with antiferromagnetic coupling strength $J_2>0$.
	Throughout this work, we set $J_1=1$ as the energy unit and use
	$g = J_2/J_1$
	as the dimensionless tuning parameter.

	To investigate this model across both phases and at finite temperatures, we combine stochastic series expansion quantum Monte Carlo (SSE-QMC) simulations with stochastic analytic continuation (SAC), self-consistent spin-wave theory (SCSW), and perturbative calculations based on exact diagonalization of an isolated cube. For zero-temperature and quantum-critical studies, we simulate even system sizes from $L = 8$ to $L = 64$ with inverse temperature $\beta=1/T=L$ (setting $k_B=1$).

	\subsection{\label{sec:sse}Stochastic series expansion quantum Monte Carlo}

	We employ the SSE-QMC method with directed-loop updates~\cite{PhysRevE.66.046701,PhysRevB.59.R14157,sandvik2010computational}.
	The partition function is expanded as
	\begin{equation}
		Z = \mathrm{Tr}\, e^{-\beta H}
		= \sum_{\alpha} \sum_{n=0}^{\infty} \frac{\beta^n}{n!}
		\langle \alpha | (-H)^n | \alpha \rangle ,
	\end{equation}
	where $\{|\alpha\rangle\}$ denotes the basis states in the $S^z$ representation.
	Using importance sampling of operator sequences, combined with loop updates, enables efficient exploration of the configuration space without a sign problem on the cubic-block lattice.

	To characterize the phase transition, we use the Binder ratio of the
	$z$ component of the staggered magnetization~\cite{PhysRevLett.47.693,PhysRevB.85.020409},
	\begin{equation}
		R_2 =
		\frac{\langle m_{sz}^4 \rangle}
		{\langle m_{sz}^2 \rangle^2},
	\end{equation}
	where $m_{sz} = \frac{1}{N} \sum_i (-1)^{x_i + y_i + z_i} S_i^{z}$
	is the $z$ component of the staggered magnetization.
	Although spin-rotation symmetry enforces $\langle m_{sz}\rangle=0$ on any finite lattice in the absence of a symmetry-breaking field, the even moments $\langle m_{sz}^2\rangle$ and $\langle m_{sz}^4\rangle$ distinguish the ordered and disordered ground states and enter the Binder ratio $R_2$.

The spin stiffness $\rho_s^{\mu}$ measures the response of the free energy $F$ to a uniform spin twist $\phi_\mu$ per microscopic bond along direction $\mu$,
\begin{equation}
	\rho_s^{\mu} = \frac{1}{N}
	\left. \frac{\partial^2 F}{\partial \phi_\mu^2} \right|_{\phi_\mu = 0},
	\qquad \mu = x, y, z.
\end{equation}
In the SSE formulation, this response is determined by the spin winding number $W_\mu = (N_\mu^{+} - N_\mu^{-})/L$ through $\rho_s^\mu = L^2\langle W_\mu^2\rangle/(\beta N)$~\cite{PhysRevB.56.11678,PhysRevB.36.8343}, which gives
\begin{equation}
	\rho_s^{\mu} = \frac{1}{\beta N}
	\left\langle \left( N_\mu^{+} - N_\mu^{-} \right)^2 \right\rangle ,
\end{equation}
where $N_\mu^{+}$ and $N_\mu^{-}$ denote the total numbers of off-diagonal operators transporting spin along the positive and negative $\mu$ directions, respectively. We use the directional average $\rho_s=(\rho_s^x+\rho_s^y+\rho_s^z)/3$.

Because a total twist angle $L\phi_\mu$ across the sample yields a scale-invariant singular free-energy contribution at criticality, $\partial^2 F/\partial\phi_\mu^2 \sim L^2$ in a $d$-dimensional thermal transition, so $\rho_s \sim L^{2-d}$~\cite{sandvik2010computational}. For $d=3$, this scaling gives $\rho_s\sim L^{-1}$ and motivates locating $T_N$ from crossings of $\rho_s L$. At a zero-temperature quantum transition with dynamical critical exponent $z$, the imaginary-time extent $\beta\sim L^z$ adds $z$ effective dimensions, reducing the leading scaling to $\rho_s\sim L^{2-(d+z)}$ along fixed $\beta/L^z$~\cite{sandvik2010computational}. For the relativistic $O(3)$ transition with $z=1$ and $d=3$, the stiffness scales as $\rho_s\sim L^{-2}$~\cite{PhysRevB.96.174414,PhysRevB.92.214401}.

Introducing the correlation-length exponent $\nu$ and an irrelevant scaling field $u$ with correction-to-scaling exponent $\omega>0$, we write the finite-size scaling forms near the quantum critical point $g_c$ at fixed $\beta/L^z$ as
\begin{align}
	\rho_s L^{d+z-2}
	&= F_{\rho}\left[
	(g-g_c)L^{1/\nu},\, \frac{\beta}{L^z},\, uL^{-\omega}
	\right], \label{eq:qcp_stiffness_scaling}\\
	R_2
	&= F_R\left[
	(g-g_c)L^{1/\nu},\, \frac{\beta}{L^z},\, uL^{-\omega}
	\right], \label{eq:qcp_binder_scaling}
\end{align}
where $F_\rho$ and $F_R$ are universal scaling functions. Here the effective spacetime dimension $D=d+z=4$ coincides with the upper critical dimension of $O(3)$ criticality. At leading order, when subleading corrections are neglected at fixed $\beta/L=1$, both $\rho_s L^2$ and $R_2$ become size independent at $g=g_c$. Away from criticality, $\rho_s L^2$ grows with $L$ in the ordered phase for $g>g_c$ and decays in the disordered phase for $g<g_c$, while the single-component Binder ratio approaches $R_2=9/5$ for an isotropically ordered three-component moment and $R_2=3$ for Gaussian fluctuations in the gapped phase. Retaining subleading corrections causes the finite-size intersections of $\rho_s L^2$ and $R_2$ to drift with $L$, and extrapolating these crossing drifts yields an estimate of the thermodynamic critical coupling $g_c$.

	For the finite-temperature thermodynamic analysis, we also measure the
	specific heat per spin and the uniform susceptibility per spin. In the SSE
	representation, the specific heat is obtained from fluctuations of the
	expansion order $n$,
	\begin{equation}
		C_v=\frac{1}{N}
		\left(\langle n^2\rangle-\langle n\rangle^2-\langle n\rangle\right).
	\end{equation}
	At zero field, the uniform susceptibility per spin is
	\begin{equation}
		\chi_u=\frac{\beta}{N}\left\langle(M_z)^2\right\rangle,
		\qquad M_z=\sum_{i=1}^{N}S_i^z.
		\label{eq:uniform_susceptibility}
	\end{equation}
	Here $M_z$ is the conserved total magnetization, with
	$\langle M_z\rangle=0$ by spin-inversion symmetry.
	The susceptibility is defined for a field along the $z$ direction.

	\subsection{\label{sec:sac}Stochastic analytic continuation}

SSE-QMC provides imaginary-time spin correlations, from which real-frequency spectra can be reconstructed by numerical analytic continuation such as the maximum entropy method~\cite{gull1984maximum,bergeron2015algorithms} or stochastic analytic continuation~\cite{PhysRevB.57.10287,PhysRevE.94.063308,beach2004identifying,PhysRevB.76.035115,reichman2009analytic,PhysRevB.78.174429,PhysRevE.81.056701,PhysRevB.101.085111,PhysRevB.102.035114}; in this work we employ SAC.

	For the isotropic model, we measure the imaginary-time correlator defined as
	\begin{equation}
		G(\mathbf{q}, \tau)
		= 3 \left\langle S^{z}_{-\mathbf{q}}(\tau)\, S^{z}_{\mathbf{q}}(0) \right\rangle .
		\label{eq:imaginary_time_correlator}
	\end{equation}
	The prefactor 3 follows from the $SU(2)$ spin-rotation symmetry of the system, and $\mathbf{q}$ denotes the transfer wave vector. The spin operator in momentum space is defined as
	\begin{equation}
		S_{\mathbf{q}}^{z}
		= \frac{1}{\sqrt{N}} \sum_{i=1}^{N}
		e^{-i \mathbf{q}\cdot \mathbf{r}_i}\, S_i^{z} .
	\end{equation}
	Here $\mathbf r_i$ is the microscopic coordinate of site $i$; this
	Fourier convention gives the extended-zone response.

	The imaginary-time correlation function $G(\mathbf{q}, \tau)$ satisfies the following integral relation with the real-frequency dynamical spin structure factor $S(\mathbf{q}, \omega)$:
	\begin{equation}
		G(\mathbf q,\tau)
		=\frac{1}{\pi}\int_0^\infty d\omega\,
		S(\mathbf q,\omega)
		\left[
		e^{-\tau\omega}+e^{-(\beta-\tau)\omega}
		\right].
	\label{eq:spectral_integral}
	\end{equation}
Specifically, we adopt the equal-weight $\delta$-function SAC scheme reviewed in Ref.~\cite{shao2023progress}. The sampling is performed
for the spectrum proportional to
$(1+e^{-\beta\omega})S(\mathbf q,\omega)$, normalized by its
integral. We represent this spectrum by equal-weight
$\delta$ functions and sample their frequencies with probability
proportional to $\exp[-\chi^2/(2\Theta)]$. Here $\chi^2$ measures
the covariance-weighted deviation from the imaginary-time data,
and $\Theta$ is the sampling temperature. We average over the
sampled spectra and restore the normalization of
Eq.~\eqref{eq:spectral_integral}.

		To reveal the structure of the magnetic excitation spectrum, we calculate the dynamical spin structure factor $S(\mathbf{q}, \omega)$ along high-symmetry momentum paths in the three-dimensional Brillouin zone. Specifically, we consider the path
	$\Gamma(0,0,0)\rightarrow M(\pi,\pi,0)\rightarrow R(\pi,\pi,\pi)\rightarrow\Gamma(0,0,0)\rightarrow X(0,0,\pi)\rightarrow M(\pi,\pi,0)$.

In this work, all dynamical correlation functions are measured on periodic cubic lattices with $L_x=L_y=L_z=L$; for the spectra presented in Sec.~\ref{sec:excitations}, we use $L=16$ and inverse temperature $\beta=L$. To interpret these spectra across both phases, we compare them with self-consistent spin-wave theory in Sec.~\ref{sec:scsw} on the ordered side and first-order triplon perturbation theory in Sec.~\ref{sec:excitations} on the disordered side.

\subsection{Self-consistent spin-wave theory}
\label{sec:scsw}

We use linear spin-wave theory (LSWT) as a semiclassical
description of the one-magnon spectrum in the N\'{e}el phase.
Magnon interactions give a leading correction of relative order
$1/s$~\cite{PhysRev.117.117}. We include this correction using
self-consistent spin-wave theory (SCSW).

	We first express the Hamiltonian in local spin frames
	aligned with the N\'{e}el reference configuration.
	Taking the reference spins along $\pm z$, we rotate
	the down spins by $\pi$ about the $y$ axis.
	All reference spins then point along $+z$, and a bond
	of type $\ell$ becomes
	\begin{equation}
		\begin{aligned}
			H_{ij}={}&-J_\ell
			\widetilde S_i^z\widetilde S_j^z\\
			&-\frac{J_\ell}{2}\left(
			\widetilde S_i^+\widetilde S_j^+
			+\widetilde S_i^-\widetilde S_j^-
			\right),
		\end{aligned}
		\label{eq:rotated_bond}
	\end{equation}
	where tildes denote local spin components and
	$\ell=1,2$ labels intra-cube and inter-cube bonds.

	The Holstein--Primakoff (HP) transformation introduces
	bosons $a_i$, whose occupation
	$\hat n_i=a_i^\dagger a_i$ counts the reduction
	of the local spin projection from $s=1/2$. On the physical subspace $n_i=0,\ldots,2s$,
	the exact representation is
	\begin{equation}
		\begin{aligned}
			\widetilde S_i^z&=s-\hat n_i,\\
			\widetilde S_i^+&=\sqrt{2s-\hat n_i}\,a_i,\\
			\widetilde S_i^-&=a_i^\dagger\sqrt{2s-\hat n_i}.
		\end{aligned}
		\label{eq:hp_exact}
	\end{equation}
	Expanding the HP square roots in Eq.~\eqref{eq:hp_exact} to the
	order required for the quartic Hamiltonian gives
	\begin{equation}
		\begin{aligned}
			\widetilde S_i^z
			&=s-\hat n_i,\\
			\widetilde S_i^+
			&=\sqrt{2s}\left(
			a_i-\frac{\hat n_i a_i}{4s}+\cdots
			\right),\\
			\widetilde S_i^-
			&=\sqrt{2s}\left(
			a_i^\dagger-\frac{a_i^\dagger\hat n_i}{4s}
			+\cdots
			\right).
		\end{aligned}
		\label{eq:hp_expansion}
	\end{equation}
	Substitution into Eq.~\eqref{eq:rotated_bond} yields
	$H=E_{\rm cl}+H_2+H_4+\cdots$,
	where $E_{\rm cl}=-\frac{3}{2}Ns^2(J_1+J_2)$
	is the classical reference energy.
	The quadratic and quartic contributions on each
	bond are
	\begin{equation}
		H_{2,ij}
		=J_\ell s\left(
		\hat n_i+\hat n_j
		-a_i a_j-a_i^\dagger a_j^\dagger
		\right)
		\label{eq:hp_quadratic}
	\end{equation}
	and
	\begin{equation}
		\begin{aligned}
			H_{4,ij}={}&-J_\ell\hat n_i\hat n_j\\
			&+\frac{J_\ell}{4}\bigl(
			\hat n_i a_i a_j+a_i\hat n_j a_j\\
			&
			+a_i^\dagger\hat n_i a_j^\dagger
			+a_i^\dagger a_j^\dagger\hat n_j
			\bigr).
		\end{aligned}
		\label{eq:hp_quartic}
	\end{equation}

	The quadratic and quartic terms are of orders
	$s$ and $s^0$, respectively.
	Thus $H_4$ provides the leading interaction
	correction of relative order $1/s$ to LSWT. LSWT retains only $E_{\rm cl}+H_2$ and neglects
	the magnon interactions contained in $H_4$.

	Fourier transformation and Bogoliubov diagonalization
	of $H_2$ for the eight-site unit cell give
	\begin{equation}
		\omega_\nu(\mathbf q)
		=s\sqrt{
			\left[3(J_1+J_2)\right]^2
			-\lambda_\nu^2(\mathbf q)},
		\label{eq:lswt_cube}
	\end{equation}
	where $\nu=1,\ldots,4$ labels the four branches,
	each carrying a twofold mode degeneracy at generic
	momenta. The quantities $\lambda_\nu(\mathbf q)$ are
	\begin{align}
		\lambda_1(\mathbf q)
		&=|f_x|+|f_y|+|f_z|,\\
		\lambda_2(\mathbf q)
		&=|f_x|-|f_y|-|f_z|,\\
		\lambda_3(\mathbf q)
		&=-|f_x|+|f_y|-|f_z|,\\
		\lambda_4(\mathbf q)
		&=-|f_x|-|f_y|+|f_z|,
	\end{align}
	with
	\begin{equation}
		|f_\mu|
		=\sqrt{
			J_1^2+J_2^2+2J_1J_2\cos(2q_\mu)},
		\qquad \mu=x,y,z.
		\label{eq:f_mu}
	\end{equation}
	Here $\mathbf q=(q_x,q_y,q_z)$ uses the microscopic
	momentum coordinates of the path above, with the
	nearest-neighbor spacing set to unity.

	We treat the quartic terms using a self-consistent
	Hartree--Fock decoupling~\cite{PhysRevB.109.134409}.
	Pairs of boson operators are replaced by their
	expectation values, yielding quadratic corrections.
	For the present model, lattice symmetry reduces
	the independent averages to the on-site occupation
	$n=\langle a_i^\dagger a_i\rangle$ and the bond-pair
	correlations $m_\ell=\langle a_i a_j\rangle$.
	The occupation reduces the local ordered moment
	to $s-n$, while $m_1$ and $m_2$ describe correlated
	fluctuations on intra-cube and inter-cube bonds,
	respectively.

	Decoupling Eq.~\eqref{eq:hp_quartic} preserves
	the quadratic bond structure of
	Eq.~\eqref{eq:hp_quadratic}.
	The correction can therefore be incorporated
	through effective exchanges
	\begin{equation}
		J_\ell^{\rm eff}
		=J_\ell\left(
		1-\frac{n}{s}+\frac{m_\ell}{s}
		\right).
		\label{eq:scsw_exchange}
	\end{equation}
	Starting from the LSWT solution, we evaluate
	$n$ and $m_\ell$ in the ground state of the
	renormalized Bogoliubov Hamiltonian and update
	$J_\ell^{\rm eff}$ until self-consistency is reached.

The SCSW dispersions of the cubic-block Heisenberg model follow directly from Eqs.~\eqref{eq:lswt_cube}--\eqref{eq:f_mu} with $J_\ell$ replaced by $J_\ell^{\rm eff}$. We then use these effective exchanges in SpinW~\cite{Toth_2015} to calculate the one-magnon spectral intensities.

For the uniform model at $g=1$, the two effective exchanges
are equal. We use the one-site crystallographic unit cell of the
simple-cubic lattice for the uniform dispersion discussed in
Sec.~\ref{sec:excitations}. The SCSW dispersion is
$\omega(\mathbf q)=6sJ^{\rm eff}\sqrt{1-\gamma_{\mathbf q}^2}$,
where $J^{\rm eff}=J_1^{\rm eff}=J_2^{\rm eff}$ and
$\gamma_{\mathbf q}=(\cos q_x+\cos q_y+\cos q_z)/3$.

	\section{Numerical results and analysis}
\label{sec:results}

We first establish the zero-temperature phase boundary
and examine its critical behavior. We then analyze
the evolution of the magnetic excitation spectra
and finally discuss the finite-temperature response.

	\subsection{\label{sec:qpt}Quantum phase transition}

\begin{figure*}[!t]
	\centering

	\begin{overpic}[width=0.33\textwidth]{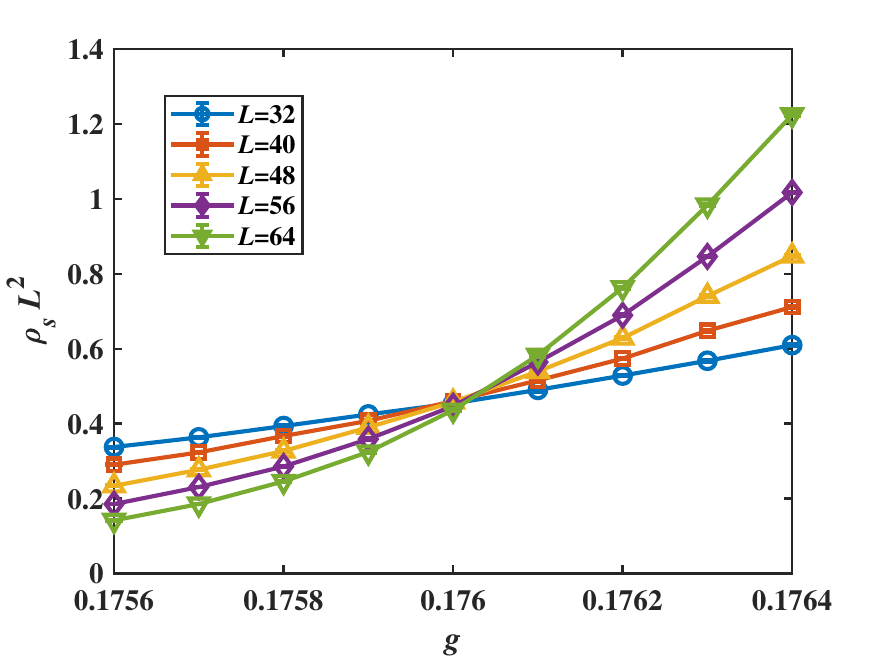}
		\put(52,15){\makebox(0,0){\small\bfseries (a)}}
	\end{overpic}\hfill
	\begin{overpic}[width=0.33\textwidth]{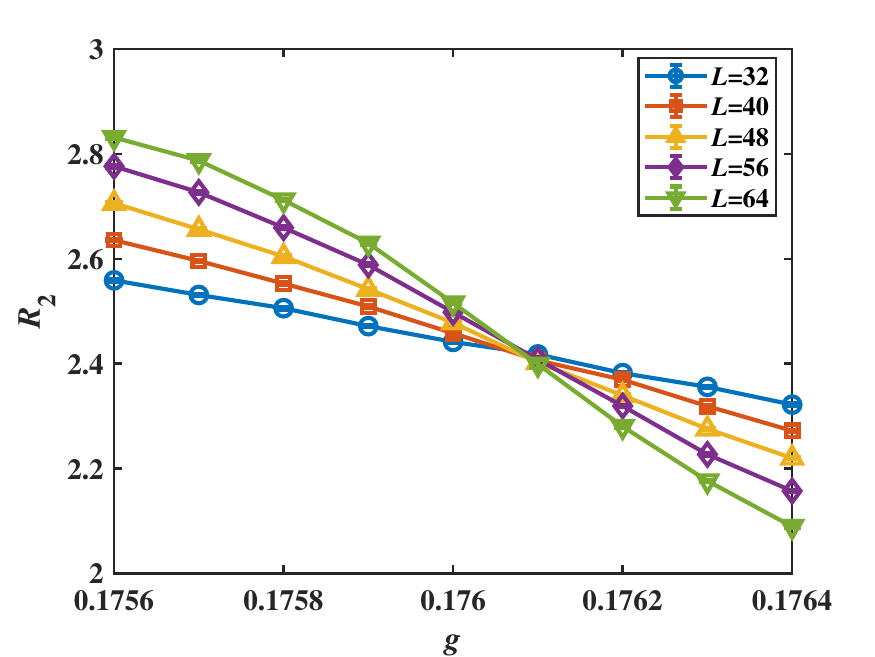}
		\put(52,15){\makebox(0,0){\small\bfseries (b)}}
	\end{overpic}\hfill
	\begin{overpic}[width=0.33\textwidth]{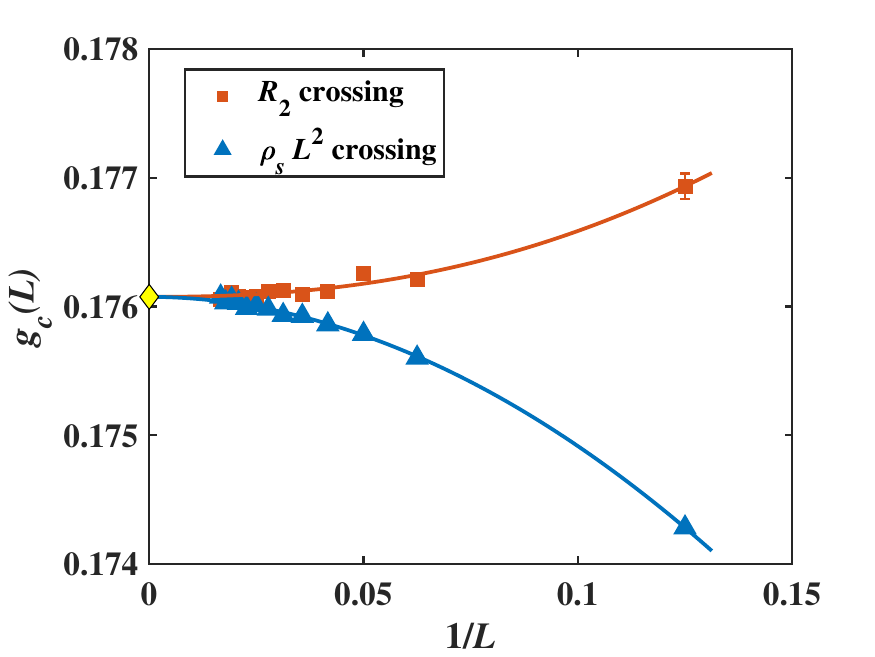}
		\put(52,15){\makebox(0,0){\small\bfseries (c)}}
	\end{overpic}

	\caption{
		Extraction of the quantum critical point $g_c$.
		Panels (a) and (b) show the scaled spin stiffness $\rho_sL^2$
		and the Binder ratio $R_2$, respectively, at inverse
		temperature $\beta=L$, as functions of the coupling ratio $g$.
		Error bars are smaller than the symbol size.
		For clarity, panels (a) and (b) show only $L=32,40,48,56,$ and $64$.
	Crossings of curves for pairs of system sizes $(L,L+8)$ define
		finite-size estimates $g_c^\rho(L)$ and $g_c^{R_2}(L)$, which
		are shown in panel (c).
		The crossing-point drift is fitted using the effective
		finite-size form
		$g_c^X(L)=g_c+a_XL^{-(1/\nu+\omega_X)}$,
		where $X=\rho,R_2$
		\cite{Beach2005,PhysRevB.92.214401}.
		A common thermodynamic critical point is used, while the correction
		parameters are observable dependent.
		The exponent $\nu=1/2$ is fixed to its mean-field value at the upper
		critical dimension, and $\omega_X$ is treated as an effective correction
		exponent.
		The joint extrapolation gives $g_c=0.17607(5)$.
	}
	\label{fig:qcp_crossings}
\end{figure*}

	\begin{figure}[t]
		\centering
 		\includegraphics[width=\columnwidth]{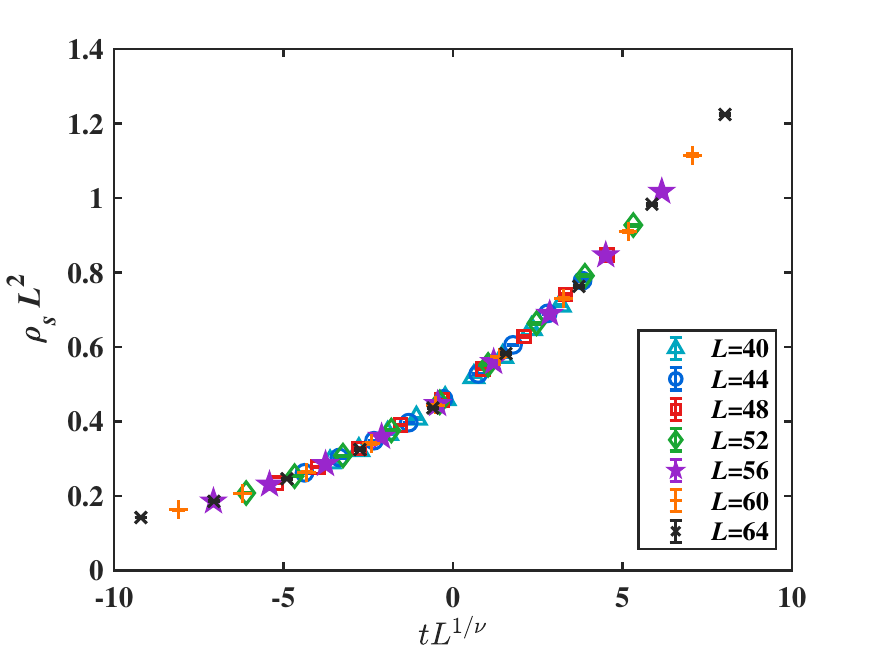}
		\caption{
		Finite-size scaling collapse of the spin stiffness
		$\rho_sL^2$ for $L=40,44,48,52,56,60,$ and $64$.
		The horizontal axis is $tL^{1/\nu}$, with
		$t=(g-g_c)/g_c$.
The collapse yields $g_c=0.17603(1)$ and $\nu=0.505(9)$.	}
		\label{fig:stiffness_collapse}
	\end{figure}

	We first discuss the ground-state phase diagram  of the cubic-block Heisenberg model. At exactly $g=J_2/J_1=0$, the inter-cube coupling
	vanishes and the system decomposes into independent eight-site cubic
	units. Each isolated cube has a nondegenerate singlet ground state, and
	the lowest magnetic excitation is a triplet separated from the ground
	state by a finite gap, which can be obtained by exact diagonalization.
	Consequently, the many-body ground state at $g=0$ is a direct product of
	cube singlets and has neither long-range magnetic order nor gapless
	magnetic excitations.

	A weak but finite inter-cube coupling $J_2$ hybridizes the local triplet
	excitations and allows them to propagate between neighboring cubes.
	However, an infinitesimal $J_2$ cannot close the finite excitation gap
	of the isolated cube immediately. The gapped state therefore remains
	stable over a finite interval $0\leq g<g_c$. We refer to this regime as
	the cube-singlet quantum-paramagnetic, or quantum-disordered, phase. It
	is characterized by short-ranged spin correlations, a vanishing
	staggered magnetization in the thermodynamic limit, and a finite
	spin gap. The spin-gap estimates in Fig.~\ref{fig:model}(c) are obtained from long-imaginary-time correlations at $R=(\pi,\pi,\pi)$ using $L=16$ ($\beta=16$); the fitting procedure and finite-size checks at representative couplings are presented in Appendix~\ref{app:gap_size}.

In the opposite uniform limit, $g=1$, one has $J_1=J_2$, and the model
reduces to the standard spin-$1/2$ nearest-neighbor Heisenberg
antiferromagnet on the simple-cubic lattice. Quantum Monte Carlo calculations have established long-range N\'{e}el order in this system, with a finite-temperature transition at $T_N=0.946(1)$ belonging to the three-dimensional classical $O(3)$ universality class~\cite{PhysRevLett.80.5196}.  At zero temperature, the ordered phase has a
finite staggered magnetization and spin stiffness, while spontaneous
breaking of continuous spin-rotation symmetry produces gapless Goldstone
spin-wave modes.

	The distinct limits at $g=0$ and $g=1$ imply at least
	one quantum phase transition as $g$ increases.
	Our results identify a single continuous transition
	at $g_c=0.17607(5)$, separating the gapped cube-singlet
	phase from the gapless N\'{e}el-ordered phase.
	As $g$ approaches $g_c$ from the ordered side, the spin stiffness vanishes continuously.

Figures~\ref{fig:qcp_crossings}(a) and \ref{fig:qcp_crossings}(b) show the finite-size crossings of $\rho_s L^2$ and $R_2$ at $\beta=L$. As expected from Eqs.~\eqref{eq:qcp_stiffness_scaling} and \eqref{eq:qcp_binder_scaling}, subleading corrections shift the crossing points between system-size pairs $(L, L+8)$ systematically with increasing $L$. Expanding the scaling functions around $g=g_c$ yields the leading drift $g_c^X(L)=g_c+a_X L^{-(1/\nu+\omega_X)}$ for $X=\rho$ or $R_2$, where $\omega_X$ is an effective correction exponent absorbing subleading and logarithmic effects~\cite{Beach2005,PhysRevB.92.214401}. Figure~\ref{fig:qcp_crossings}(c) displays these crossing points against $1/L$. We fit the crossing drift over $L=8$--$64$ with $\nu=1/2$ fixed. The joint extrapolation of the $\rho_s L^2$ and $R_2$ crossings gives the thermodynamic estimate $g_c=0.17607(5)$.

We next study the critical scaling of the spin stiffness directly. Because the staggered magnetization breaks continuous spin-rotation symmetry spontaneously, the transition at $z=1$ belongs to the $(3+1)$-dimensional $O(3)$ universality class~\cite{Sachdev2011,PhysRevB.92.214401} at its upper critical dimension $D=d+z=4$, where the leading correlation-length exponent is $\nu=1/2$. Neglecting the subleading terms in Eq.~\eqref{eq:qcp_stiffness_scaling} at fixed $\beta/L=1$ and introducing the reduced coupling $t=(g-g_c)/g_c$, we analyze the data for $L=40$--$64$ using the leading scaling form
\begin{equation}
	\rho_sL^2=F\left(tL^{1/\nu}\right),
	\qquad t=\frac{g-g_c}{g_c}.
\end{equation}
Varying both $g_c$ and $\nu$ in the collapse in
Fig.~\ref{fig:stiffness_collapse}, we obtain $g_c=0.17603(1)$
and $\nu=0.505(9)$. The uncertainty in $g_c$ reflects the
variation with the range of system sizes included in the fit.
The uncertainty in $\nu$ is the bootstrap standard deviation
for $L=40$--$64$. The fitted $g_c$ lies within the uncertainty
of the crossing extrapolation, and the fitted exponent is
consistent with the leading $O(3)$ value $\nu=1/2$.

	\subsection{\label{sec:excitations}Magnetic excitations}

	\begin{figure*}[!t]
		\centering

		\setlength{\tabcolsep}{2pt}
		\renewcommand{\arraystretch}{1}

		\begin{tabular}{@{}cccc@{}}

		\panelimg{\includegraphics[width=0.235\textwidth]{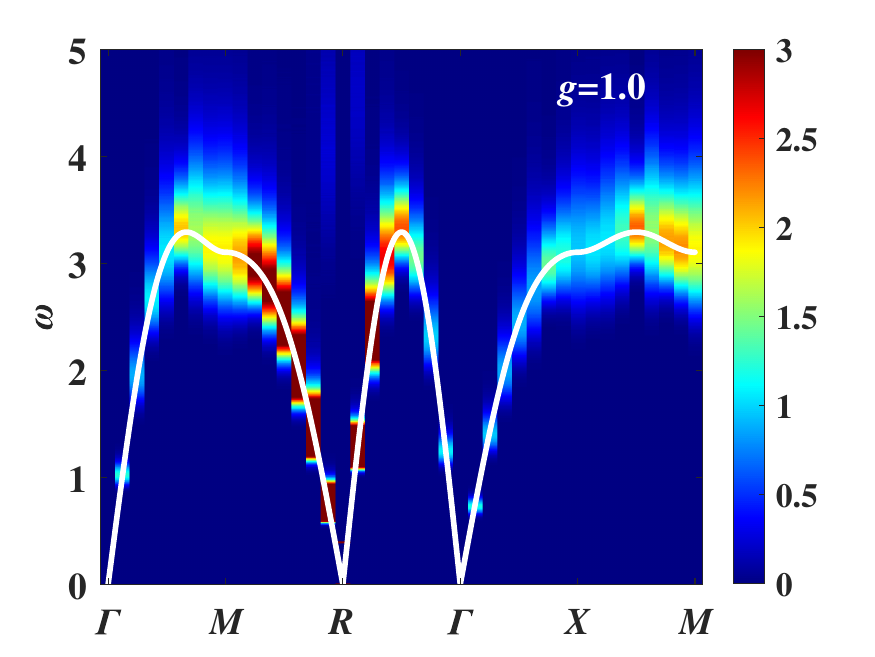}}{a1} &
			\panelimg{\includegraphics[width=0.235\textwidth]{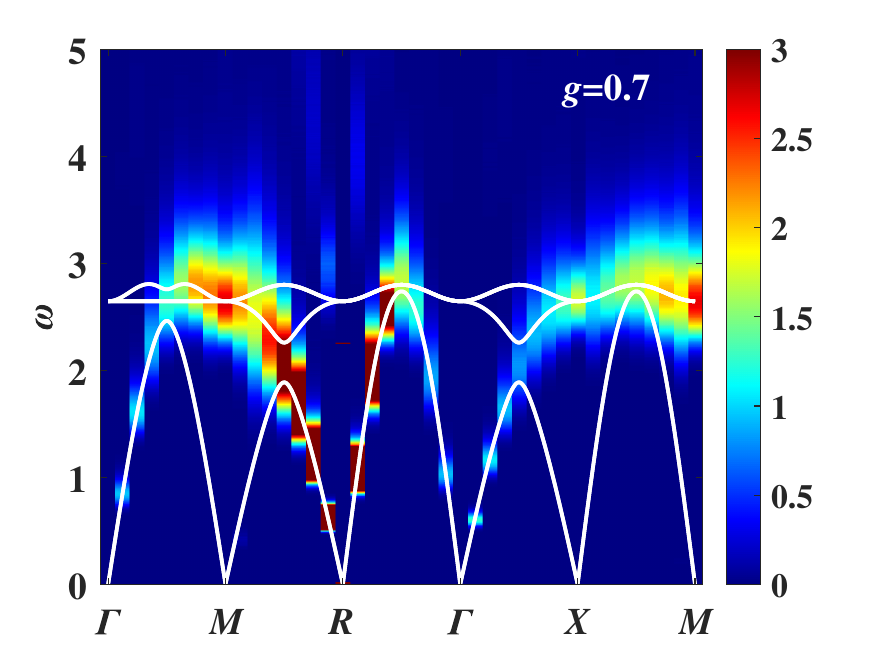}}{b1} &
			\panelimg{\includegraphics[width=0.235\textwidth]{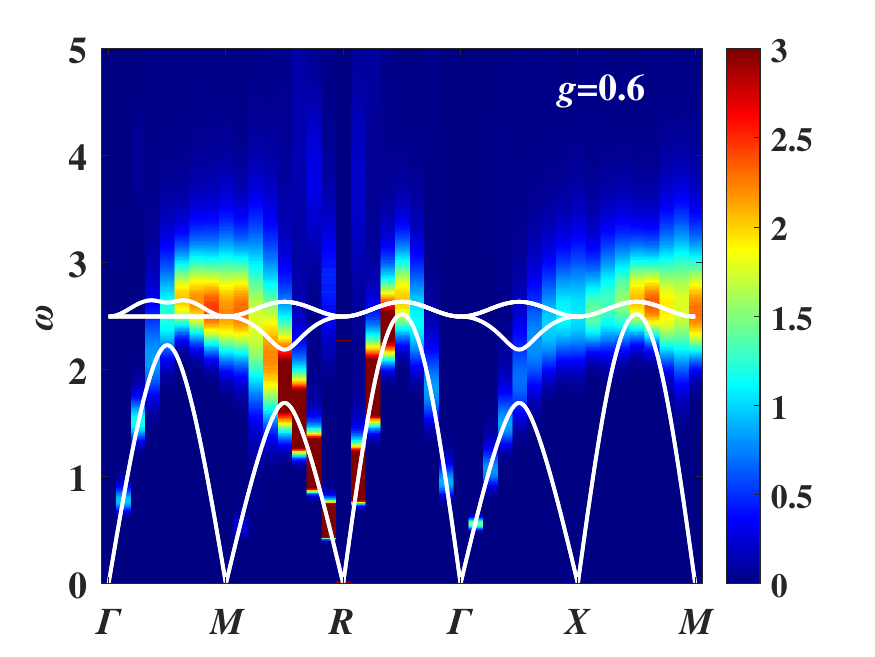}}{c1} &
			\panelimg{\includegraphics[width=0.235\textwidth]{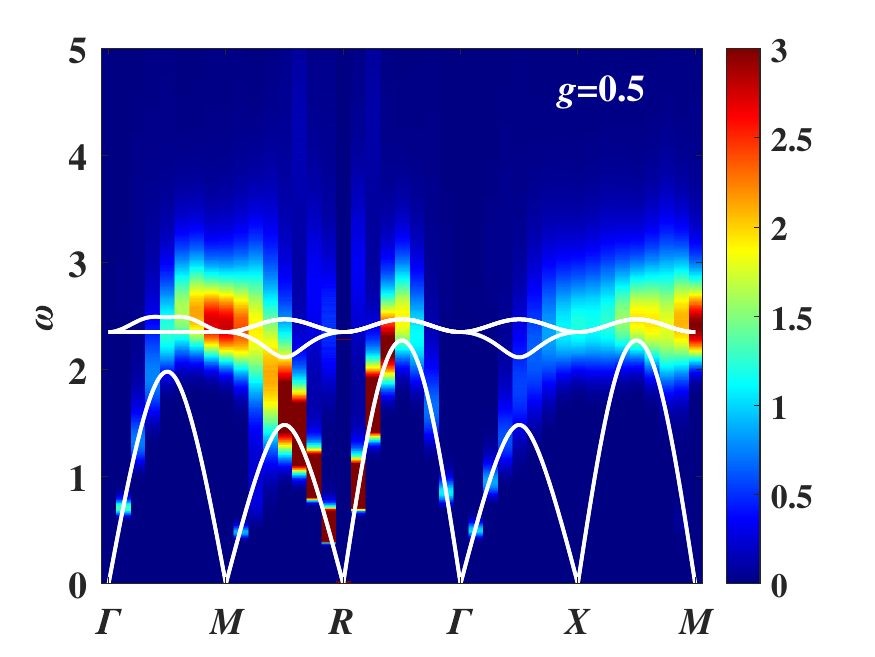}}{d1}
			\\[3pt]

			\panelimg{\includegraphics[width=0.235\textwidth]{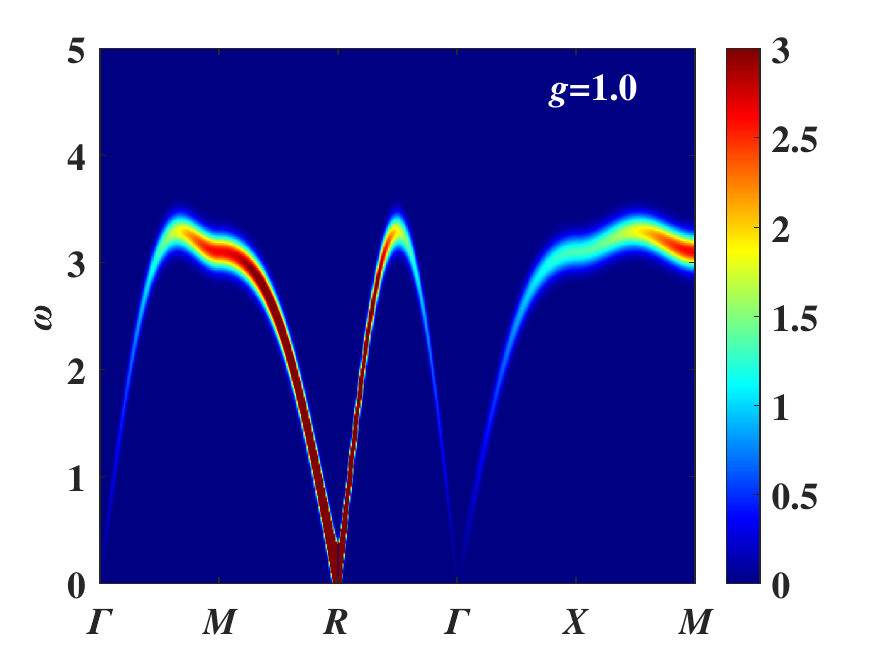}}{a2} &
			\panelimg{\includegraphics[width=0.235\textwidth]{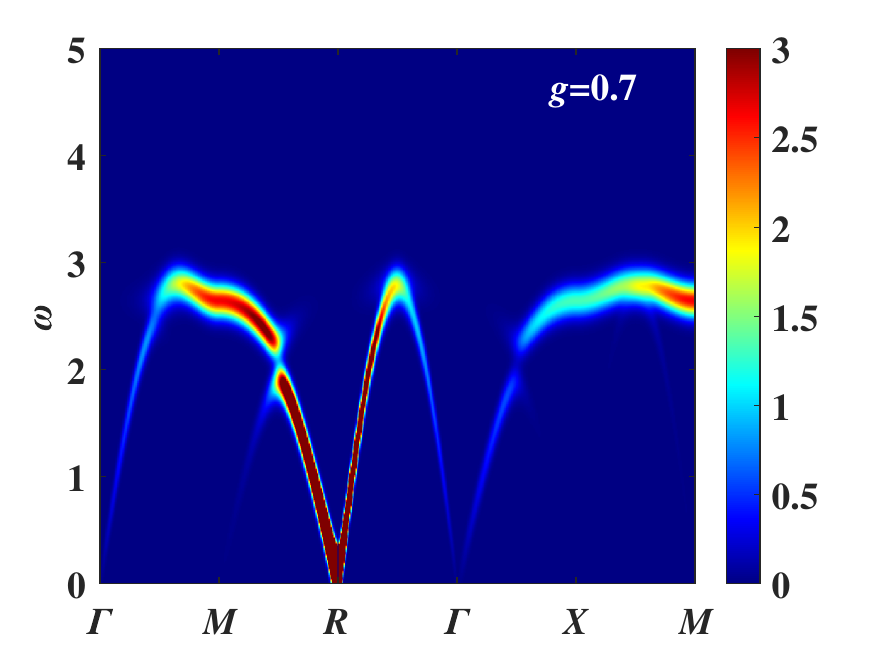}}{b2} &
			\panelimg{\includegraphics[width=0.235\textwidth]{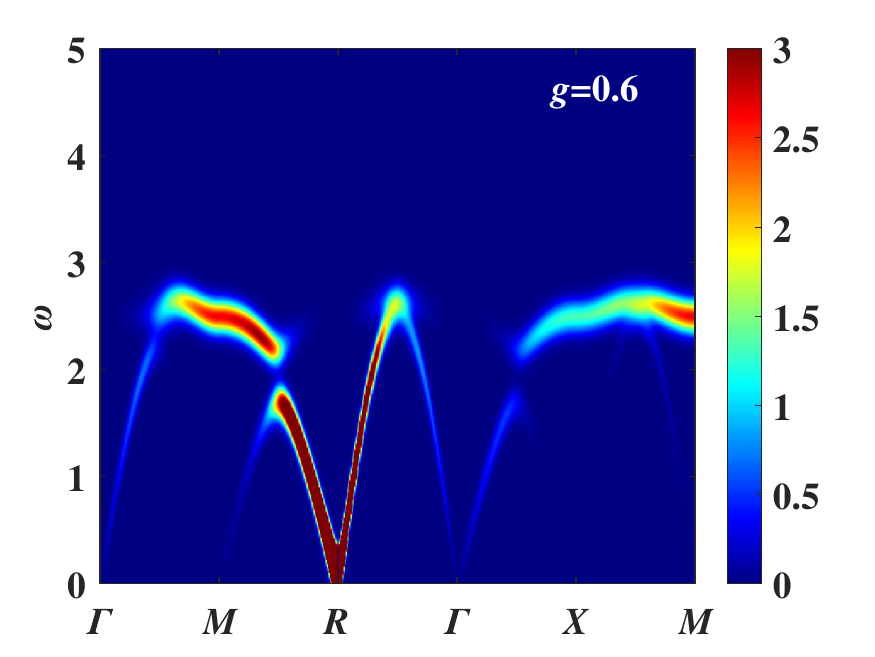}}{c2} &
			\panelimg{\includegraphics[width=0.235\textwidth]{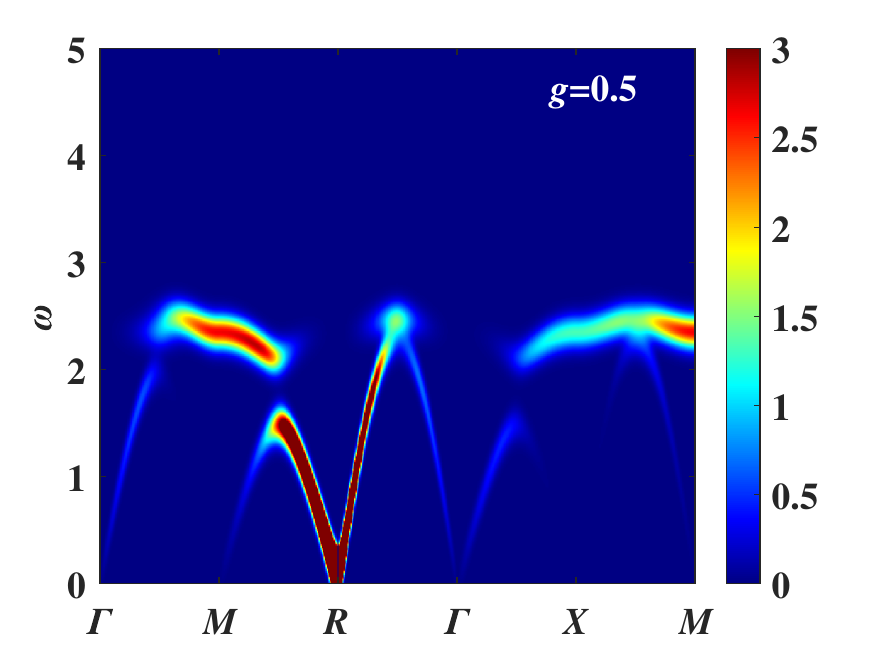}}{d2}
			\\[3pt]

			\panelimg{\includegraphics[width=0.235\textwidth]{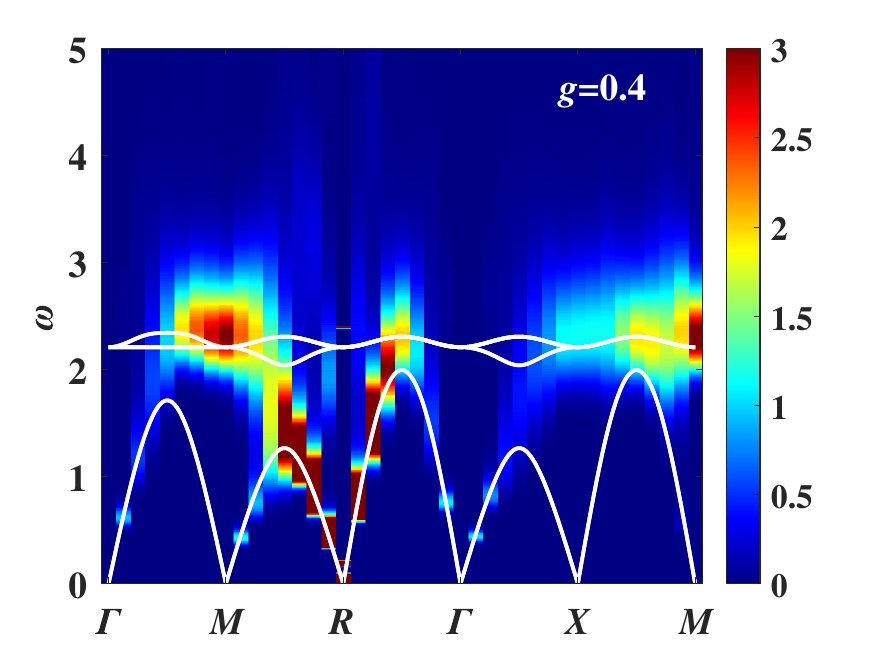}}{e1} &
			\panelimg{\includegraphics[width=0.235\textwidth]{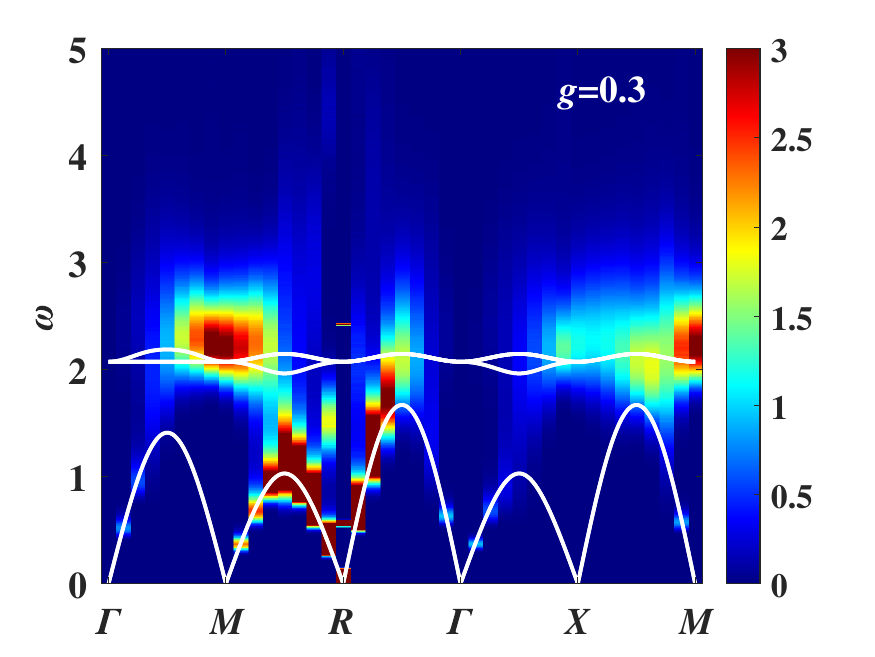}}{f1} &
			\panelimg{\includegraphics[width=0.235\textwidth]{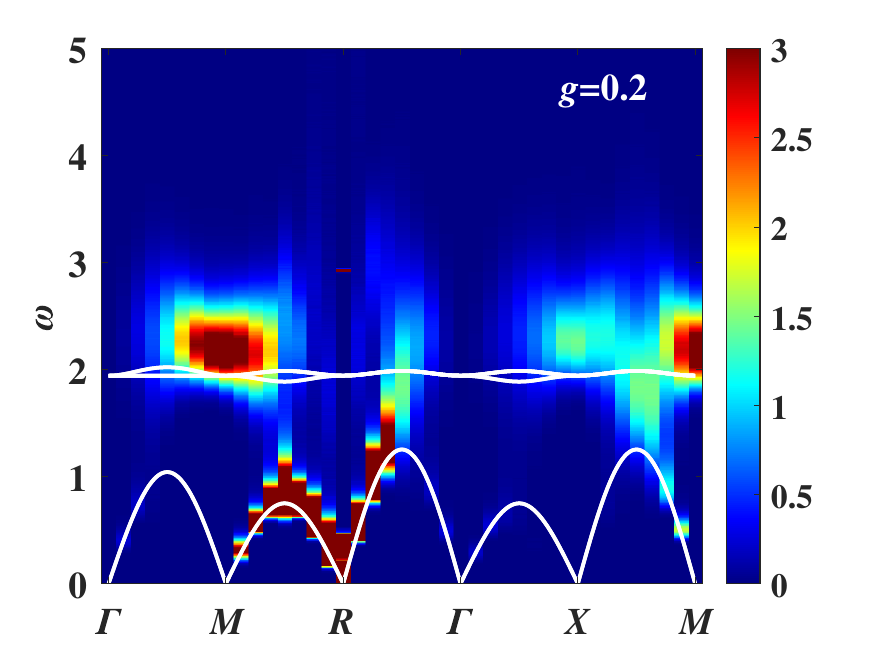}}{g1} &
			\panelimg{\includegraphics[width=0.235\textwidth]{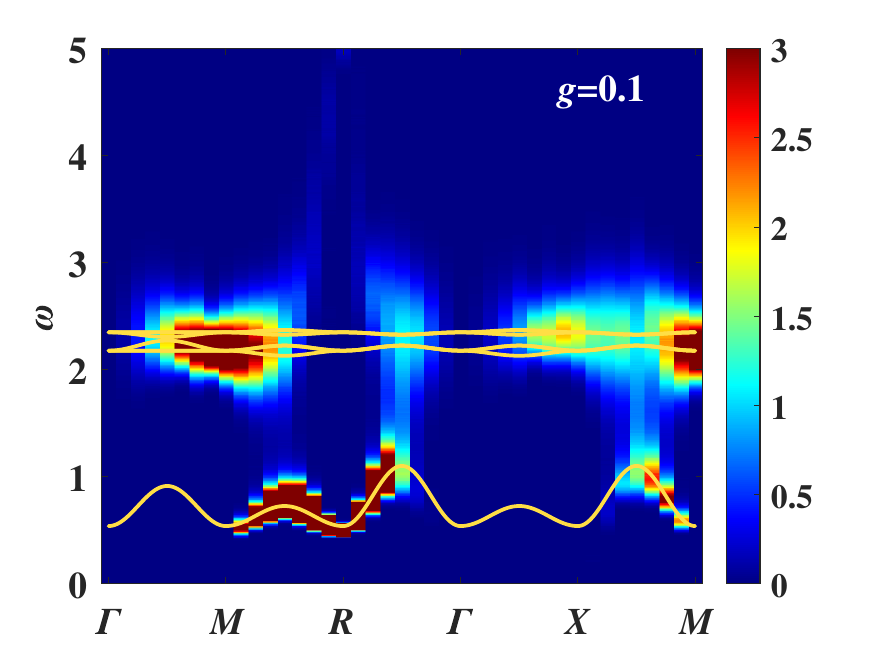}}{h1}
			\\[3pt]

			\panelimg{\includegraphics[width=0.235\textwidth]{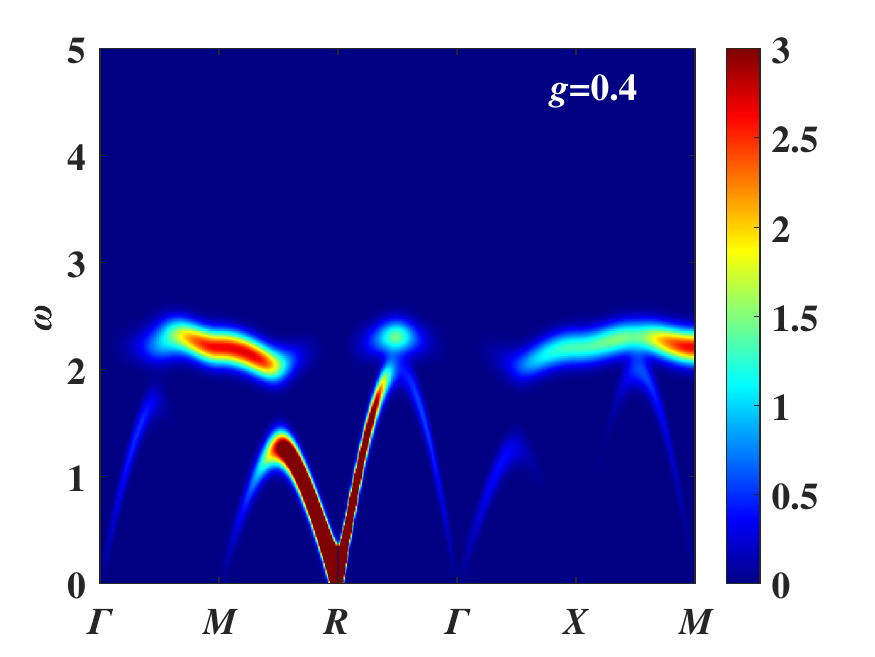}}{e2} &
			\panelimg{\includegraphics[width=0.235\textwidth]{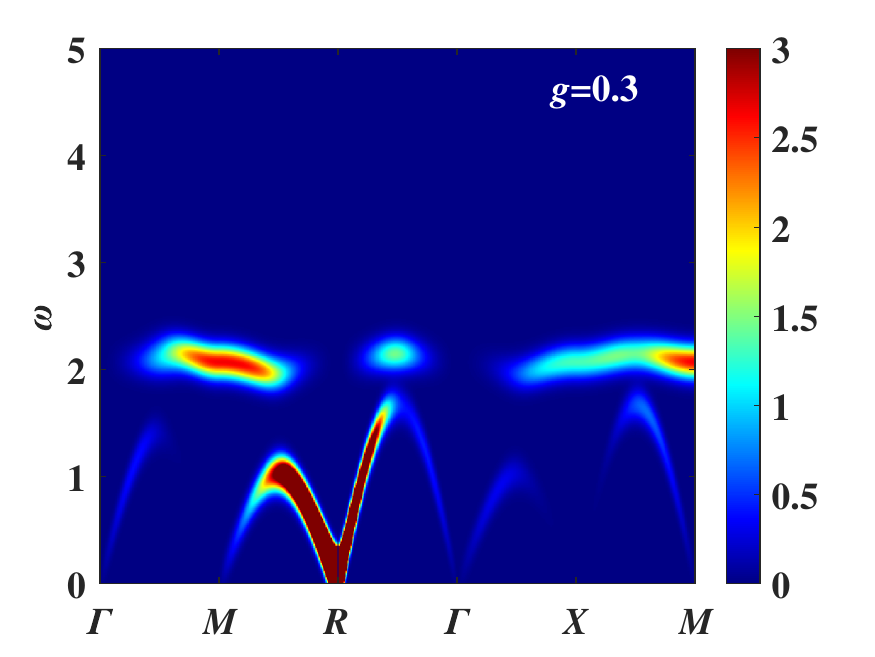}}{f2} &
			\panelimg{\includegraphics[width=0.235\textwidth]{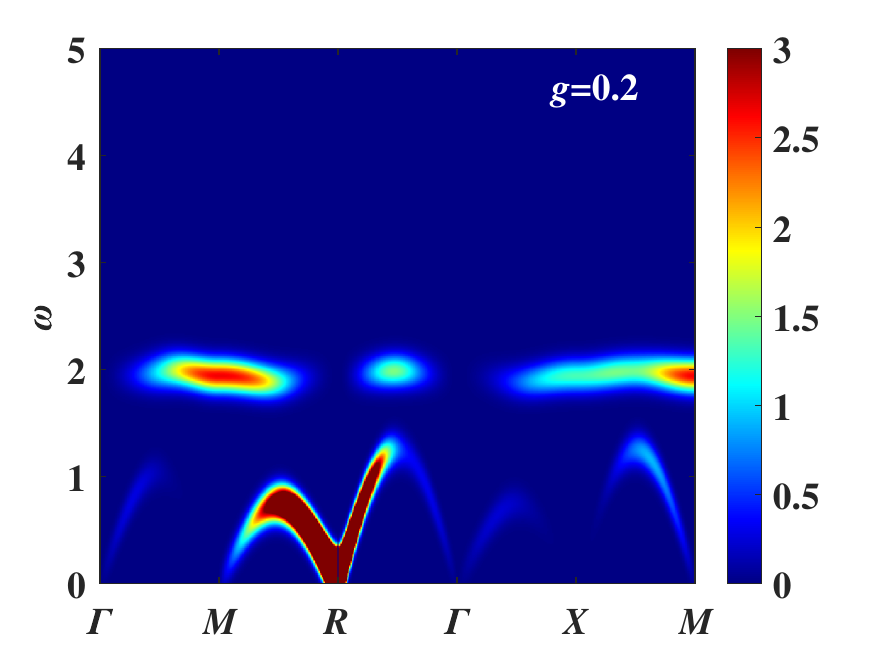}}{g2} &
			\panelimg{\includegraphics[width=0.235\textwidth]{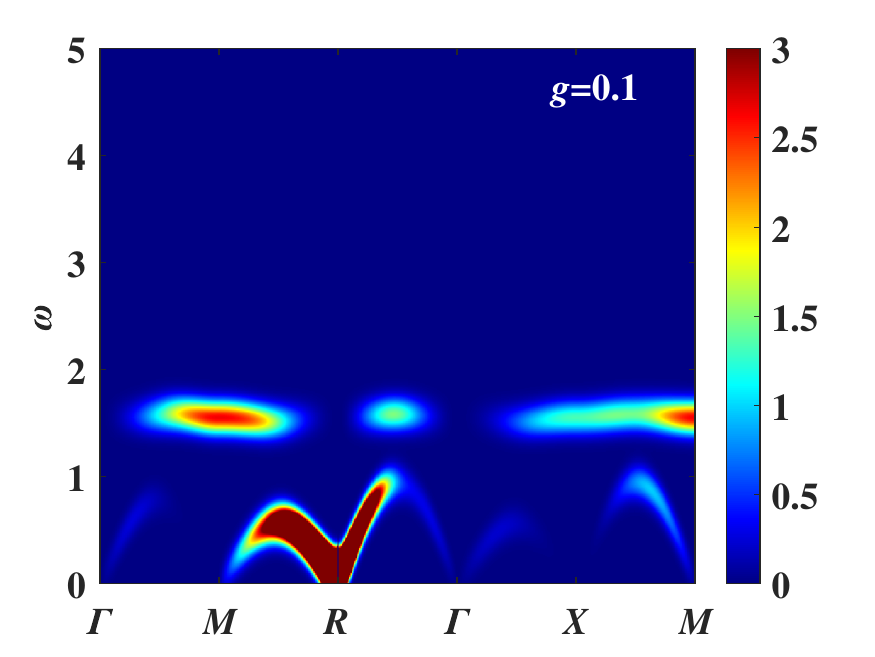}}{h2}
			\\[3pt]

		\end{tabular}

		\caption{
			Dynamic spin structure factor
			$S(\mathbf{q},\omega)$ of the
			three-dimensional cubic-block
			Heisenberg model along the
			high-symmetry path
			$\Gamma \rightarrow M \rightarrow R
			\rightarrow \Gamma \rightarrow X
			\rightarrow M$.
			Panels (a1)--(h1) show the spectra
			obtained from SSE-QMC combined with
			SAC.
			The white curve in (a1) shows the SCSW magnon dispersion
			of the uniform simple-cubic model. The white curves in
			(b1)--(g1) show the SCSW dispersions calculated using
			the $2\times2\times2$ unit cell.
			The yellow lines in panel (h1) show the inter-cube
			triplet dispersions obtained from first-order perturbation theory
			for $T_1$, $T_2$, and $T_3$.
			Panels (a2)--(g2) show the SCSW one-magnon spectra
			with Gaussian broadening of FWHM $0.25J_1$.
			Panel (h2) shows LSWT about an assumed N\'{e}el state
			for comparison only.
			The panel pairs (a1,a2), (b1,b2),
			(c1,c2), (d1,d2), (e1,e2), (f1,f2),
			(g1,g2), and (h1,h2) correspond,
			respectively, to
			$g=J_2/J_1=1.0$, $0.7$, $0.6$,
			$0.5$, $0.4$, $0.3$, $0.2$, and $0.1$.
			Energies are expressed in units of $J_1$.
		}

		\label{fig:4}
	\end{figure*}

Having established the ground-state phase boundary and quantum critical universality class, we now examine how the dynamical spin excitations evolve across $g_c$. Figure~\ref{fig:4} shows the dynamical spin structure factor $S(\mathbf q,\omega)$ obtained from SSE-QMC
	combined with SAC along the high-symmetry path
	defined in Sec.~\ref{sec:sac} and illustrated in
	Fig.~\ref{fig:model}(b).
	To make weak spectral features visible, the color scale is capped
	at $S(\mathbf q,\omega)=3$, so all larger values are shown
	in the same color.

We compare the QMC-SAC spectra with the SCSW results
of Sec.~\ref{sec:scsw}. In Fig.~\ref{fig:4}(a1), the white
curve shows the SCSW magnon dispersion of the uniform
simple-cubic antiferromagnet at $g=1$, calculated using
a one-site unit cell. The SCSW dispersions in panels
(b1)--(g1) are calculated using the eight-site cubic cell.

Within the N\'{e}el-ordered regime, reducing $g$ from
unity makes the intra-cube and inter-cube bonds
increasingly inequivalent and reconstructs the
excitation spectrum.
The acoustic branch remains gapless at $R$ in the
thermodynamic limit, as required by the spontaneous breaking of spin-rotation symmetry.  With decreasing $g$, the weaker coupling $J_2$ reduces inter-cube propagation,
while the internal cube excitation energies remain set primarily by $J_1$. Consequently, the separation between the low- and high-energy modes becomes increasingly pronounced.

In panels (b1) and (c1) of Fig.~\ref{fig:4}, the SCSW dispersions follow the low-energy QMC-SAC branches near $R$ at $g=0.7$ and $0.6$, and capture the overall energy scale near $M$. However, the high-energy QMC-SAC response near $M$ is significantly broader than the sharp one-magnon peaks in panels (b2) and (c2), reflecting multi-magnon continuum contributions and strong quantum fluctuations that neither LSWT nor SCSW captures. In SCSW, the folding into the eight-site cubic cell already splits the low- and high-energy branches as soon as $g<1$; in the QMC-SAC spectra, however, this separation becomes clearly resolved only at smaller $g$ because of the finite energy resolution of SAC at higher frequencies.

Panels (d1)--(f1) of Fig.~\ref{fig:4} show that the
low-energy branch remains dispersive as $g$ decreases
from $0.5$ to $0.3$. The high-energy feature becomes
less dispersive and separates from the low-energy branch,
reflecting weaker propagation between cubes.

At $g=0.2$, just inside the N\'{e}el-ordered phase, Fig.~\ref{fig:4}(g1) still displays a gapless low-energy branch near $R$, clearly separated from a nearly flat high-energy band. In the cube-singlet phase at $g=0.1$,
Fig.~\ref{fig:4}(h1) shows a gapped dispersive branch
and a flat high-energy band. At this coupling,
long-range N\'{e}el order is absent and the SCSW decoupling around a classical ordered state breaks
down; therefore, Fig.~\ref{fig:4}(h2) shows unrenormalized
LSWT about an assumed N\'{e}el state for comparison only,
illustrating that spin-wave theory fails to capture the
gapped triplon physics. Instead, the yellow curves overlaid on Fig.~\ref{fig:4}(h1) are the inter-cube triplon dispersions obtained from first-order perturbation theory in $J_2$ starting from the exact eigenstates of an isolated cube, as summarized below (see Appendix~\ref{app:triplon_pert} for more details).

\begin{figure}[t]
	\centering
	\includegraphics[width=\columnwidth]{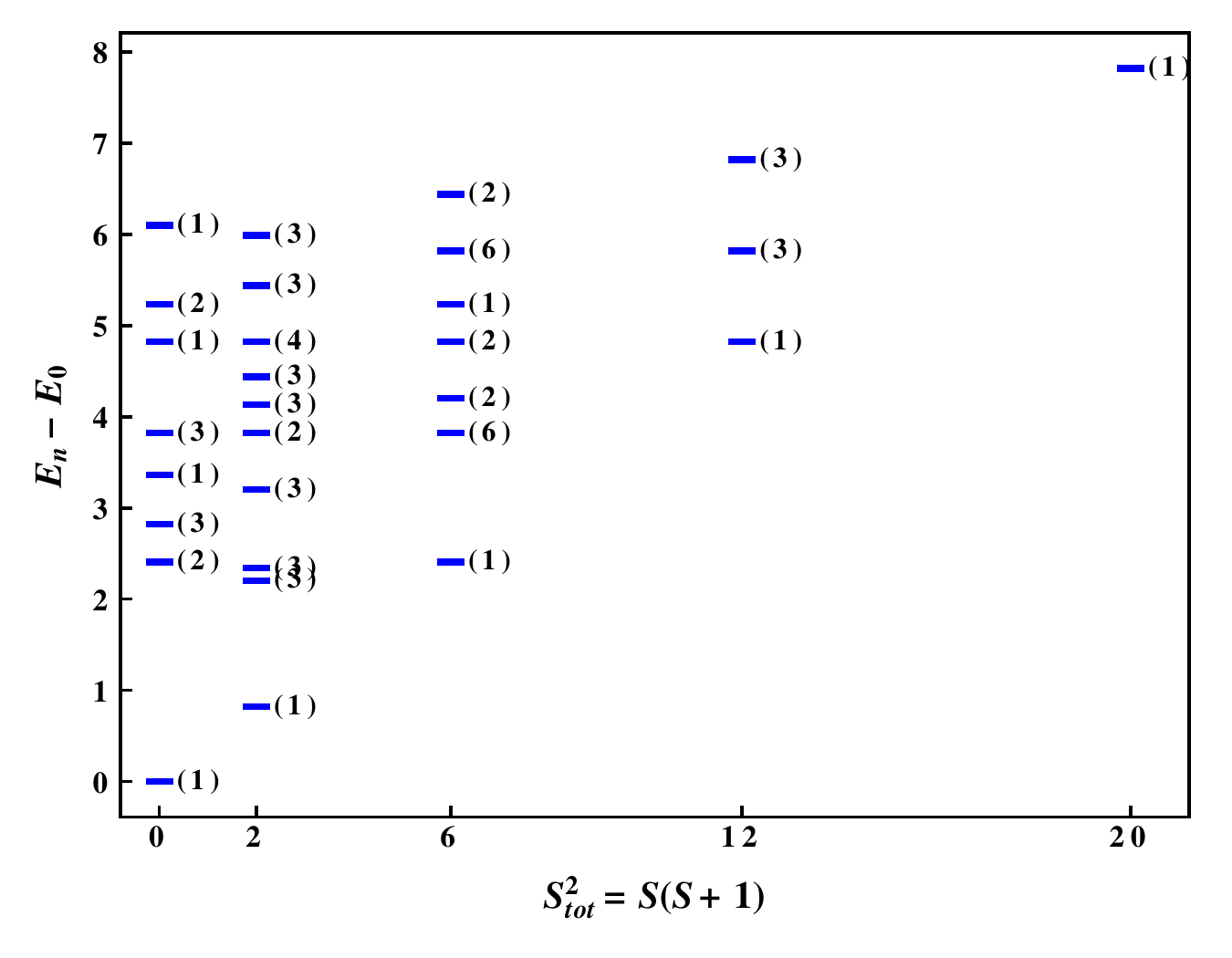}
	\caption{Energy spectrum of the isolated spin-$1/2$
		Heisenberg cube in the $M_z=0$ sector. Levels are grouped
		by total spin $S$. Numbers in parentheses give the
		multiplicity within this sector.}
	\label{fig:isolated_cube}
\end{figure}

To identify the triplon excitations, we start from the energy spectrum of an isolated
cube. Figure~\ref{fig:isolated_cube} shows the levels obtained by exact diagonalization (ED) in the $M_z=0$ sector, where $M_z=\sum_{i=1}^{8}S_i^z$ is the eigenvalue of the total cube spin component $S_{\rm tot}^z$. The singlet ground-state energy is
$E_0=-4.820089374375$. We label the $S=1$ triplet energy levels
by $T_\lambda$ in order of increasing energy $E_\lambda$
and define triplet gaps $\Delta_\lambda=E_\lambda-E_0$.
The three lowest triplet gaps are $\Delta_1=0.8201$,
$\Delta_2=2.2021$, and $\Delta_3=2.3389$.
At fixed $M_z=0$, $T_1$ has only one state, whereas $T_2$ and $T_3$
each have three states, distinguished by their reflection
parities. Appendix~\ref{app:cube_vb} gives the details
of the diagonalization and the valence-bond representations.

	\begin{table*}[t]
		\caption{
			Isotropic local magnetic transition weights from the singlet ground state
			$G$ to the triplet manifolds $T_\lambda$ of the isolated eight-site cube.
			The weights are summed over all eight sites and all three spin components
			and are calculated using
			Eq.~\eqref{eq:cube_transition_rate}. Numerical values below
			$10^{-12}$ are reported as zero.
		}
		\label{tab:cube_transition_rates}

		\raggedright
		\resizebox{\textwidth}{!}{
			\begin{ruledtabular}
				\begin{tabular}{lllllllllll}
					Transition process
					& $G\!\rightarrow\!T_1$
					& $G\!\rightarrow\!T_2$
					& $G\!\rightarrow\!T_3$
					& $G\!\rightarrow\!T_4$
					& $G\!\rightarrow\!T_5$
					& $G\!\rightarrow\!T_6$
					& $G\!\rightarrow\!T_7$
					& $G\!\rightarrow\!T_8$
					& $G\!\rightarrow\!T_9$
					& $G\!\rightarrow\!T_{10}$ \\

					$\Delta_\lambda$
					& 0.820089
					& 2.202055
					& 2.338895
					& 3.202055
					& 3.820089
					& 4.131197
					& 4.438123
					& 4.820089
					& 5.438123
					& 5.990176 \\

					Isotropic transition weight
					& 2.807740
					& 2.131587
					& 0.983668
					& 0
					& 0
					& 0.025842
					& 0.028439
					& 0.022291
					& 0
					& 0.000432
				\end{tabular}
			\end{ruledtabular}
		}
	\end{table*}

To determine which isolated-cube levels contribute most
strongly to the dynamic spin structure factor, we calculate the transition
weights from the singlet ground state $|G;0,0\rangle$. A
single-site spin operator can excite this singlet ground state only to
states with total spin $S=1$ (triplet states). We write these states as $|T_{\lambda,\alpha};1,M_z\rangle$, where the last two labels give the total spin $S$ and $M_z$. The index $\alpha=1,\ldots,d_\lambda$ labels
the distinct triplets at energy $E_\lambda$. The spin spectral
weight summed over sites and spin components is
\begin{equation}
	\mathcal I_{G\rightarrow T_\lambda}
	=3\sum_{j=1}^{8}\sum_{\alpha=1}^{d_\lambda}
	\left|
	\langle T_{\lambda,\alpha};1,0|S_j^z|G;0,0\rangle
	\right|^2,
	\label{eq:cube_transition_rate}
\end{equation}
where the factor of 3 accounts for the three equivalent
spin components. Since $|G;0,0\rangle$ has total spin $S=0$,
the operator $S_j^z$ maps it exclusively into the $S=1$, $M_z=0$
subspace. By completeness of the $S=1$, $M_z=0$ states and the spin-$1/2$ identity $(S_j^z)^2=1/4$, summing Eq.~\eqref{eq:cube_transition_rate} over all triplet manifolds $\lambda$ yields the exact sum rule
\begin{equation}
	\sum_{\lambda}\mathcal I_{G\rightarrow T_\lambda}
	=3\sum_{j=1}^{8}\langle G;0,0|(S_j^z)^2|G;0,0\rangle
	=3\times 8\times \frac{1}{4}=6.
\end{equation}
Table~\ref{tab:cube_transition_rates} shows that $T_1$,
$T_2$, and $T_3$ carry $98.72\%$ of the total weight.
The higher triplet levels carry only $1.28\%$.
Because this weight is below the resolution limit of the QMC-SAC method, they do not manifest as a distinct additional high-energy band in Fig.~\ref{fig:4}(h1), even though they are physically present. We therefore retain the three lowest triplet levels.

To get the dispersions of triplon excitations of $T_1$, $T_2$ and $T_3$, we use the first-order perturbation theory which is shown with detail in Appendix~\ref{app:triplon_pert}. These dispersions are shown below:
\begin{align}
	\omega_1^{(1)}(\mathbf q)
	&=\Delta_1-2j_1\bigl[
	\cos(2q_x)+\cos(2q_y)+\cos(2q_z)\bigr],
	\label{eq:triplet_dispersion_1}\\
	\omega_{2,x}^{(1)}(\mathbf q)
	&=\Delta_2+2j_2\bigl[
	\cos(2q_x)-\cos(2q_y)-\cos(2q_z)\bigr],
	\label{eq:triplet_dispersion_2}\\
	\omega_{3,x}^{(1)}(\mathbf q)
	&=\Delta_3+2j_3\bigl[
	-\cos(2q_x)+\cos(2q_y)+\cos(2q_z)\bigr].
	\label{eq:triplet_dispersion_3}
\end{align}
Here Eqs.~\eqref{eq:triplet_dispersion_2} and \eqref{eq:triplet_dispersion_3} give one representative ($x$) branch of the threefold-degenerate $T_2$ and $T_3$ manifolds; the other two branches of each manifold, $\omega_{2,y}^{(1)}$, $\omega_{2,z}^{(1)}$ and $\omega_{3,y}^{(1)}$, $\omega_{3,z}^{(1)}$, are obtained by cyclically permuting $(q_x,q_y,q_z)$ in Eqs.~\eqref{eq:triplet_dispersion_2} and \eqref{eq:triplet_dispersion_3}. The effective triplon hopping amplitudes are set by the transition weights in Table~\ref{tab:cube_transition_rates} via $j_\lambda=J_2\mathcal I_{G\rightarrow T_\lambda}/(6d_\lambda)$, giving $j_1=0.4680J_2$, $j_2=0.1184J_2$, and $j_3=0.0546J_2$. In Fig.~\ref{fig:4}(h1), the $T_1$ dispersion closely follows the gapped low-energy branch, while the $T_2$ and $T_3$ dispersions fall within the energy range of the flat high-energy band.

	\subsection{\label{sec:thermal_transition}Thermal transition and thermodynamic properties}
	\begin{figure}[t]
		\centering

		\begin{overpic}[width=0.95\columnwidth]{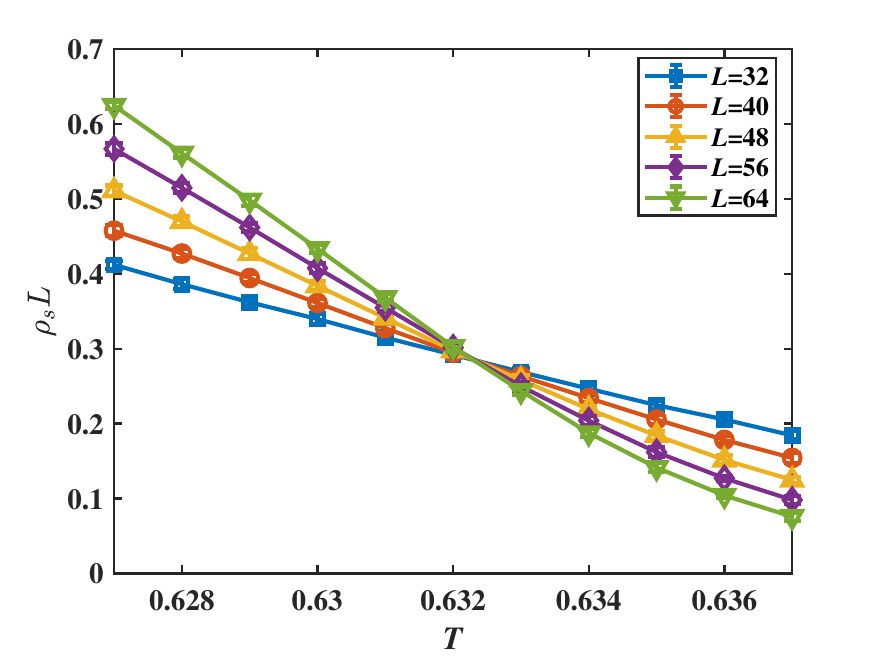}
			\put(16,65){\makebox(0,0)[lt]{\small\bfseries (a)}}
		\end{overpic}

		\par\vspace{0.15cm}

		\begin{overpic}[width=0.95\columnwidth]{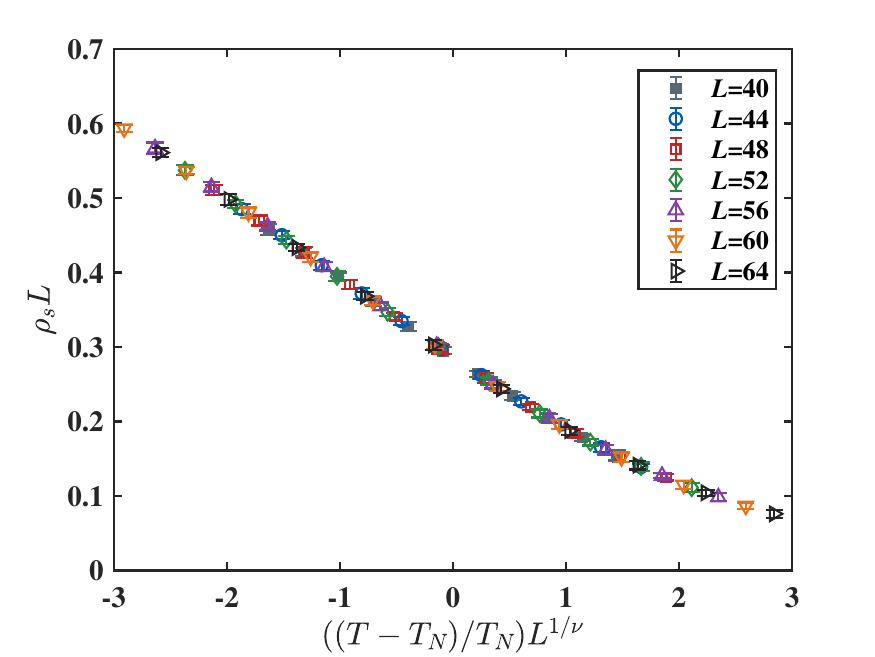}
			\put(16,65){\makebox(0,0)[lt]{\small\bfseries (b)}}
		\end{overpic}

		\caption{
			Procedure for determining the N\'{e}el temperature $T_N$,
			using $g=0.5$ as an example.
			(a) Temperature dependence of the scaled spin stiffness
			$\rho_sL$ for system sizes $L=32,40,48,56,$ and $64$.
			(b) Data collapse of $\rho_sL$ for the largest system sizes.
			The best-fitting critical exponent is $\nu=0.70(3)$,
			and the resulting N\'{e}el temperature is $T_N=0.6323(2)$.
		}
		\label{fig:TN_determination}
	\end{figure}

	\begin{figure}[!t]
		\centering

		\includegraphics[width=0.95\columnwidth]{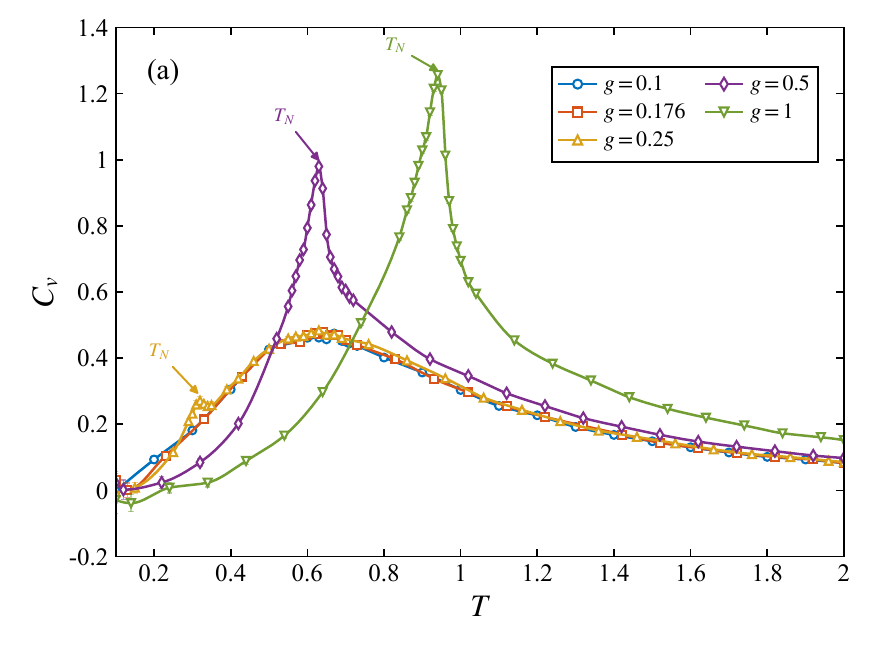}

		\par\vspace{0.15cm}

		\includegraphics[width=0.95\columnwidth]{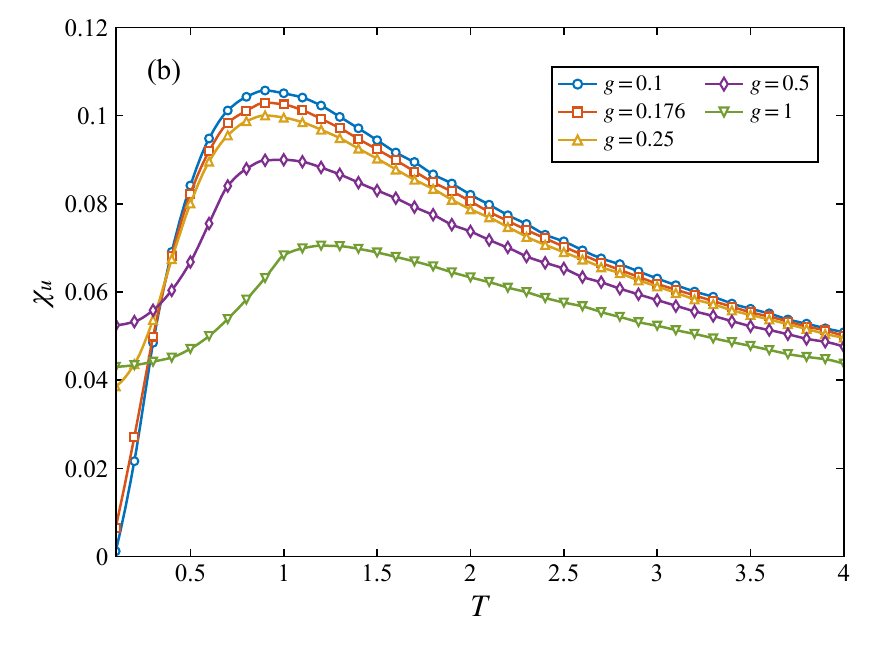}

		\caption{
Thermodynamic response of the cubic-block Heisenberg model at $L=32$: (a) specific heat per spin $C_v$ and (b) uniform susceptibility per spin $\chi_u$ as functions of temperature. Colors and marker shapes distinguish the coupling ratios $g=0.1$, $0.176$, $0.25$, $0.5$, and $1$. In (a), color-matched arrows indicate the N\'{e}el temperatures $T_N$ determined from the spin stiffness, and markers are displayed more densely near the peaks and $T_N$ than elsewhere. In (b), markers are displayed uniformly in temperature.
		}
		\label{fig:thermal_observables}
	\end{figure}

	The isolated-cube spectrum provides a local excitation
	scale. We now examine how this scale appears in the
	thermodynamic properties alongside the N\'{e}el ordering
	temperature.

For $g<g_c$, heating thermally populates
magnetic excitations above the gap. We find no stable
finite-temperature crossing in the spin stiffness or Binder
ratio over the sizes and temperatures studied, consistent
with a smooth crossover to the paramagnet.

Figure~\ref{fig:TN_determination}(a) shows the crossings
of $\rho_sL$ at $g=0.5$. To estimate the N\'{e}el temperature $T_N$, we collapse
the data using the three-dimensional finite-temperature
scaling form
	\begin{equation}
		\rho_s L = f\left[\frac{T-T_N}{T_N}L^{1/\nu}\right],
	\end{equation}
	where $f$ is a scaling function, $T_N$ is the N\'{e}el temperature,
	and $\nu$ is the correlation-length critical exponent.
For $L=40$--$64$, the collapse in
Fig.~\ref{fig:TN_determination}(b) gives
$T_N=0.6323(2)$ and $\nu=0.70(3)$.
The exponent is close to the three-dimensional classical
$O(3)$ value, $\nu=0.7112(5)$~\cite{PhysRevB.65.144520}.

Furthermore, the N\'{e}el temperatures $T_N$ at different values of $g$ are determined from the crossings of the scaled spin stiffness $\rho_s L$ and plotted in Fig.~\ref{fig:model}(c). Representative crossings for $g=0.3$ and $g=1$ are presented in Appendix~\ref{app:TN_crossings}. The finite-size crossing at $g=1$ lies close to the thermodynamic-limit value $T_N=0.946(1)$ reported by Sandvik~\cite{PhysRevLett.80.5196}. Near $g_c$, the dependence of $T_N(g)$ on $g$ agrees well with the leading $(3+1)$-dimensional mean-field scaling relation $T_N\propto(g-g_c)^{\nu z}=(g-g_c)^{1/2}$~\cite{Sachdev2011,PhysRevB.92.214401}.

	To reveal how the local and collective thermal scales evolve with
	the inter-cube coupling, Fig.~\ref{fig:thermal_observables} compares
	specific heat $C_v$ and uniform magnetic susceptibility $\chi_u$ for representative coupling ratios on both sides
	of $g_c$. For weak inter-cube coupling, $C_v$ exhibits a broad
	maximum near $T\simeq0.6$, whose position changes little from the
	quantum-disordered regime up to approximately $g=0.3$. This scale is close to the isolated-cube value $T_{\rm cube}^*=0.6148$ obtained from exact diagonalization, indicating that the broad
	maximum is governed primarily by short-range intra-cube correlations
	and the local cube excitation spectrum.

On the magnetically ordered side of the quantum critical point, as illustrated by $g=0.25$, the specific heat exhibits two distinct features reflecting different physical scales: a sharp lower-temperature peak at $T_N$ marking the onset of long-range N\'{e}el order, and a broad higher-temperature maximum near $T_{\rm cube}^*$ driven by short-range intra-cube correlations. As $g$ increases, $T_N(g)$ shifts upward
	toward the local cube scale, while the position of the broad
	cube-related maximum remains nearly unchanged for weak inter-cube
	coupling. Around $g\simeq0.35$, the two features begin to overlap
	and evolve into a single peak, which continuously approaches the
	specific-heat feature of the uniform simple-cubic antiferromagnet.

	The uniform susceptibility in Fig.~\ref{fig:thermal_observables}(b)
	provides complementary information about the thermal population of magnetic
	excitations. At $g=0.1$, $\chi_u$ is strongly suppressed at low temperature
	and increases upon heating, consistent with thermally activated magnetic
	excitations above a gapped cube-singlet ground state. The near-critical
	curve at $g=0.176$ shows a weaker suppression over the displayed temperature
	range. For these weak couplings, the broad maximum in $\chi_u$ sits at a higher temperature than that in $C_v$ because $C_v$ reflects all thermal excitations including nonmagnetic singlets, whereas $\chi_u$ probes only magnetic multiplets weighted by $M_z^2$.

For $g=0.25$ and $0.5$, the uniform susceptibility varies weakly at low temperature and approaches a finite zero-temperature limit. In the N\'{e}el-ordered phase, spontaneous breaking of $SU(2)$ symmetry produces gapless spin-wave excitations and allows a uniform field to cant the staggered moments transversely, yielding a nonzero susceptibility as $T\to 0$~\cite{sandvik2010computational}. At $g=1$,
	the behavior is consistent with the simple-cubic results
	in Fig.~5 of Ref.~\cite{Lw2009PropertiesOT}.

	\section{Conclusions and outlook}
\label{sec:conclusions}

The cubic-block Heisenberg model undergoes a continuous quantum
phase transition from the cube-singlet phase to the N\'{e}el-ordered
phase as the inter-cube exchange increases. A joint extrapolation
of the spin-stiffness and Binder-ratio crossings gives
$g_c=0.17607(5)$. The effective correlation-length exponent
$\nu=0.505(9)$ is consistent with the leading mean-field value
$\nu=1/2$ for $(3+1)$-dimensional $O(3)$ criticality. On the ordered
side, the finite-temperature scaling is consistent with the
three-dimensional classical $O(3)$ universality class.

In the N\'{e}el-ordered phase, SCSW describes the low-energy magnon
dispersion. As the inter-cube exchange decreases, the high-energy
spectral features become less dispersive. At weak coupling, the
comparison with first-order triplon dispersions connects the gapped
low-energy branch to the lowest triplet of the isolated cube.
The dispersions from the next two triplet levels lie within the
energy range of the flat high-energy band.

Near $g_c$ on the ordered side, the N\'{e}el temperature lies well
below the broad specific-heat maximum associated with intra-cube
correlations. The two thermal features approach each other as the
inter-cube exchange increases. Together, the excitation spectra
and the thermal response show how the energy scales of an isolated
cube persist while coupling between cubes establishes long-range
order. These results provide benchmarks for cold-atom experiments
in optical lattices, where varying the exchange between cubes could
test the predicted evolution of the excitation spectrum and the
N\'{e}el temperature.

\begin{acknowledgments}
	We thank Xuyang Liang, Hexuan Zheng, Langye He, and Muwei Wu for helpful discussions.
	This project is supported by NKRDPC-2022YFA1402802,
	NSFC-12474248, NSFC-12494591, NSFC-92565303,
	Guangdong Provincial Key Laboratory of Magnetoelectric
	Physics and Devices (No.~2026B1212170049),
	Research Center for Magnetoelectric Physics of Guangdong
	Province (2024B0303390001), and Guangdong Provincial
	Quantum Science Strategic Initiative
	(GDZX2601002, GDZX2401010).
\end{acknowledgments}

\clearpage
\appendix
\section{Finite-size effects on the spin gap}
\label{app:gap_size}

At low temperatures, the spectrum at $ R=(\pi,\pi,\pi)$
is dominated by transitions from the ground state.
The corresponding discrete spectrum is
$S(R,\omega)\simeq\pi\sum_{n>0}A_n\delta(\omega-\Delta_n)$.
Substituting this discrete spectrum into Eq.~\eqref{eq:spectral_integral} gives
\begin{equation}
	G( R,\tau)\simeq
	\sum_{n>0} A_n
	\left[e^{-\Delta_n\tau}
	+e^{-\Delta_n(\beta-\tau)}\right],
	\label{eq:gap_spectral}
\end{equation}
where $\Delta_n=E_n-E_0$ is an excitation energy and
$A_n$ is its spectral weight. Higher-energy contributions
decay more rapidly with imaginary time. When the lowest
excitation with nonzero spin spectral weight dominates,
the correlation function reduces to
\begin{equation}
	G( R,\tau)\simeq A
	\left[e^{-\Delta_{\mathrm{fit}}\tau}
	+e^{-\Delta_{\mathrm{fit}}(\beta-\tau)}\right].
	\label{eq:gap_fit}
\end{equation}
The second term accounts for propagation around the finite
imaginary-time interval and gives the symmetry
$G(R,\tau)=G(R,\beta-\tau)$.

\begin{figure}[!t]
	\centering

	\begin{overpic}[width=0.95\columnwidth]{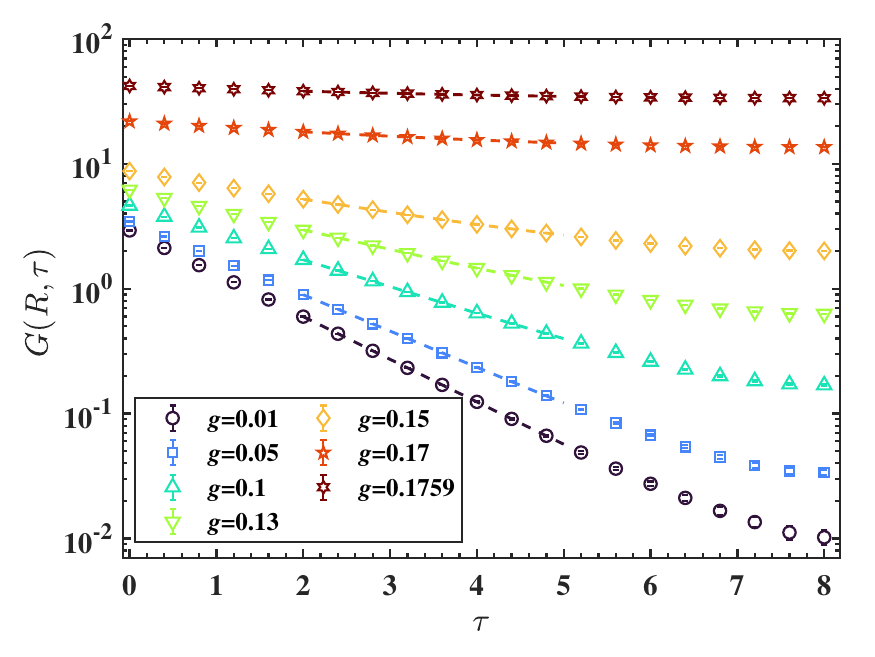}
		\put(15,65){\makebox(0,0)[lt]{\small\bfseries (a)}}
	\end{overpic}

	\par\vspace{0.18cm}

	\begin{overpic}[width=0.95\columnwidth]{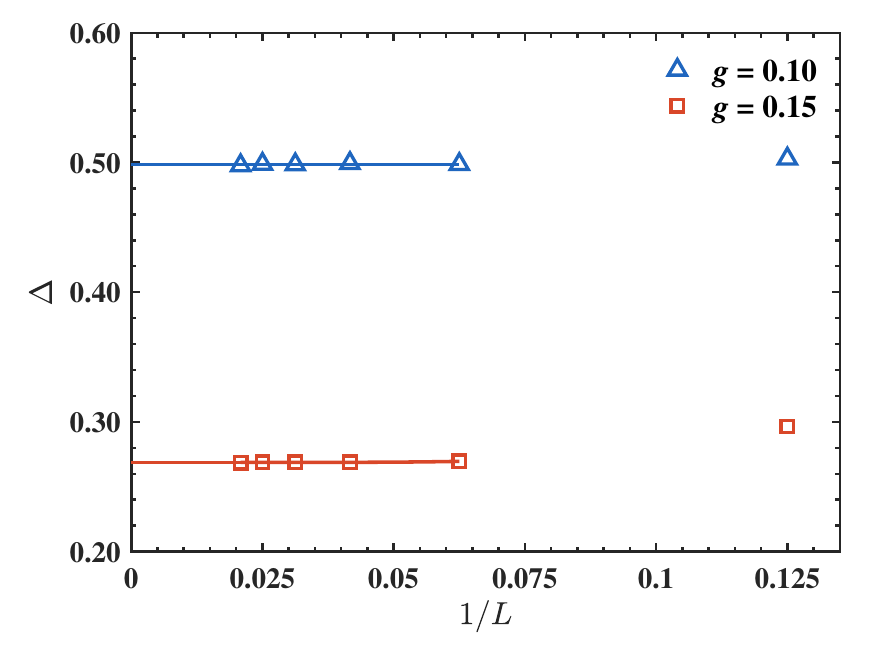}
		\put(16,65){\makebox(0,0)[lt]{\small\bfseries (b)}}
	\end{overpic}

	\caption{
		Spin-gap extraction and finite-size effects.
		(a) Imaginary-time spin correlations at
		$R=(\pi,\pi,\pi)$ for $L=16$ and
		$\beta =16$ at different coupling ratios.
		Dashed curves are fits to Eq.~\eqref{eq:gap_fit}
		over $2\leq\tau J_1\leq5$.
		(b) Size dependence of the gap at $g=0.10$ and $0.15$.
		For $L\geq16$, the blue line gives the mean gap at $g=0.10$
		and the red curve gives the gap at $g=0.15$ obtained by
		fitting $1/\Delta$ to Eq.~\eqref{eq:gap_size_extrapolation}.
	}
	\label{fig:gap_size}
\end{figure}

For the $L=16$ data in Fig.~\ref{fig:gap_size}(a),
we fit Eq.~\eqref{eq:gap_fit} over
$2\leq\tau J_1\leq5$, with $A$ and
$\Delta_{\mathrm{fit}}$ as free parameters and weights
set by the inverse squared standard errors.

Figure~\ref{fig:gap_size}(b) examines the size dependence
at $g=0.10$ and $0.15$, using
$L=8,16,24,32,40$, and $48$.
The shift at $L=8$ is most pronounced for $g=0.15$.
For this coupling, we follow Loh\"ofer and
Wessel~\cite{PhysRevLett.118.147206} and fit the inverse gap to
\begin{equation}
	\frac{1}{\Delta(L)}=\frac{1}{\Delta_\infty}+B e^{-L/\ell},
	\label{eq:gap_size_extrapolation}
\end{equation}
where $\ell$ is the decay length and $B$ is the amplitude.
An equal-weight fit for $L\geq16$ gives
$\Delta_\infty\simeq0.2688$. Including $L=8$ changes
the estimate by less than $10^{-5}J_1$.

At $g=0.10$, the gaps for $L\geq16$ vary too little to
constrain the decay length. Their mean gives
$\Delta\simeq0.4986$. As a check, fitting the inverse
gap over all six sizes gives $\Delta_\infty\simeq0.49858$.
At both couplings, the $L=16$ gaps lie within $0.3\%$ of
these estimates.

\clearpage
\section{N\'{e}el temperature from spin-stiffness crossings}
\label{app:TN_crossings}

\begin{figure}[!htb]
	\centering
	\begin{overpic}[width=0.91\columnwidth]{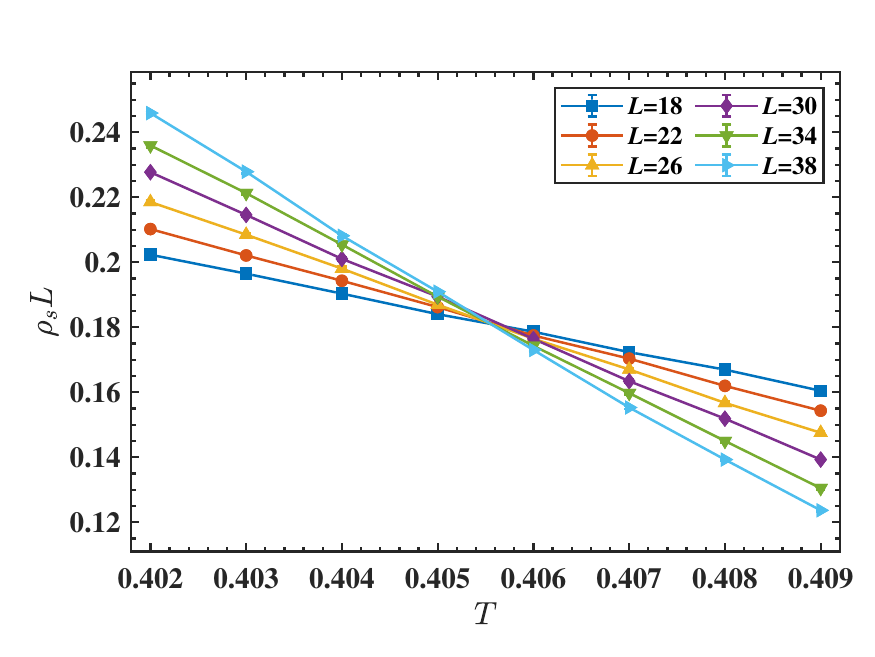}
		\put(21,17){\makebox(0,0){\small\bfseries (a)}}
	\end{overpic}\par\vspace{1pt}
	\begin{overpic}[width=0.91\columnwidth]{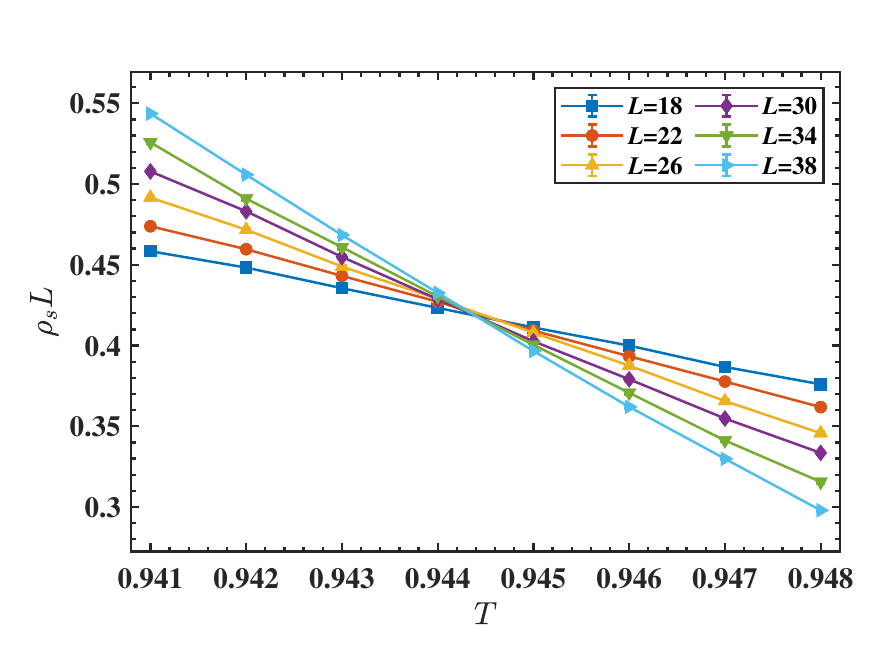}
		\put(21,17){\makebox(0,0){\small\bfseries (b)}}
	\end{overpic}
	\caption{Scaled spin stiffness $\rho_sL$ near the
		N\'{e}el temperature at (a) $g=0.3$ and (b) $g=1$.
		The lines connect the sampled temperatures as guides to the eye.}
	\label{fig:TN_crossings}
\end{figure}

Figure~\ref{fig:TN_crossings} shows $\rho_sL$ for
$L=18,22,26,30,34$, and $38$. For $L=34$ and $38$, the
crossings give $T_\times/J_1=0.406(1)$ at $g=0.3$ and
$0.944(1)$ at~\mbox{$g=1$}.
We read the crossings off the plots to the precision of the
sampled temperature grid and assign one temperature step,
$\delta T=0.001$, as the uncertainty in each estimate.
This resolution suffices to locate the phase boundary in
Fig.~\ref{fig:model}(c). A more precise thermodynamic-limit
estimate would require finer temperature sampling and a
finite-size extrapolation.

\begin{figure*}[t]
	\centering
	\includegraphics[width=0.66\textwidth,trim=0 60bp 0 0,clip]{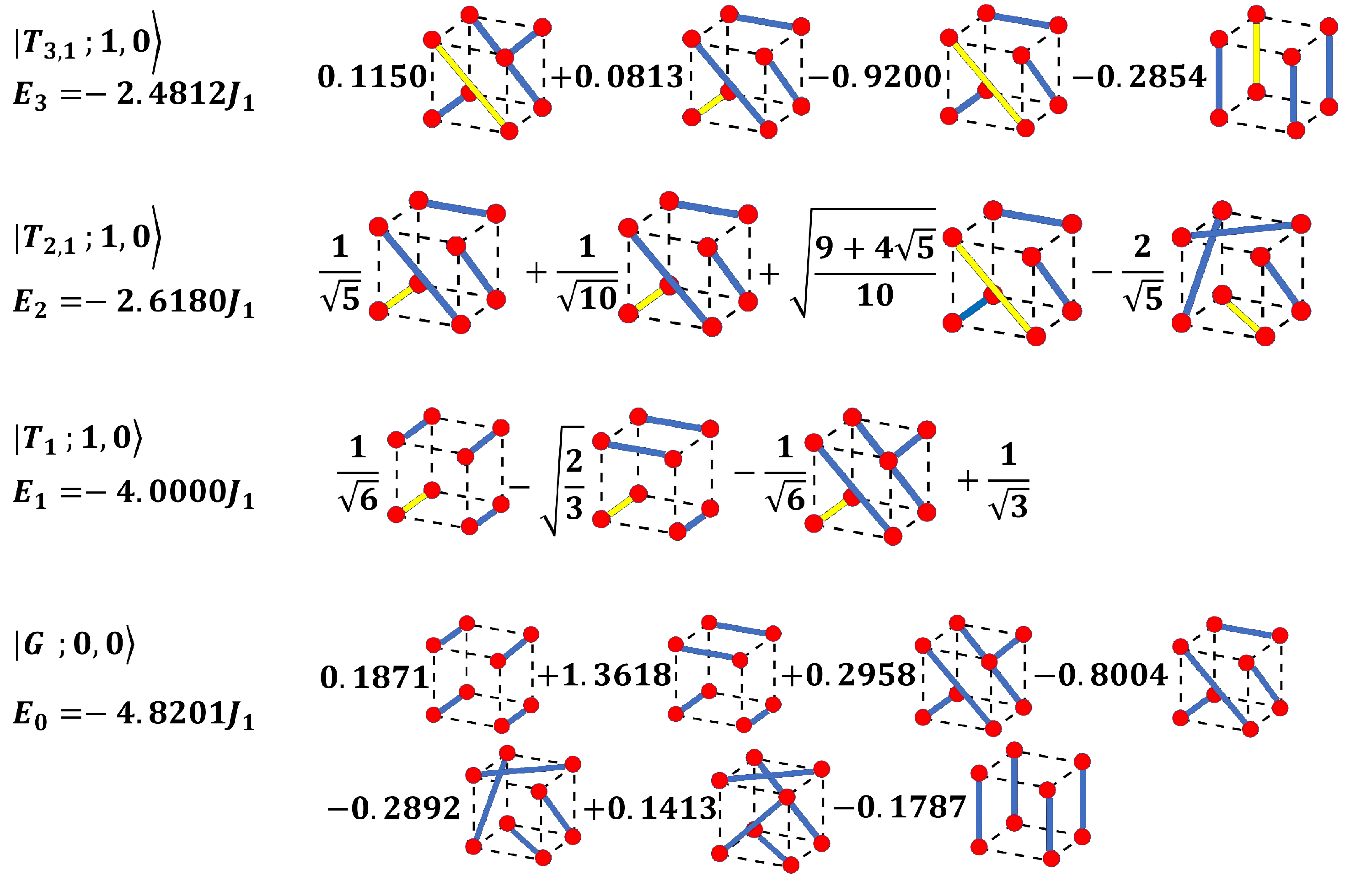}
	\caption{Valence-bond representations of the isolated-cube
		ground state $G$ and representative $M_z=0$ states from the
		three lowest triplet levels. The reflection parities are
		$(+,+,+)$ for $G$, $(-,-,-)$ for $T_1$, $(+,-,-)$ for
		$T_{2,1}$, and $(+,+,-)$ for $T_{3,1}$. The last two states
		correspond to $T_{2,x}$ and $T_{3,z}$ in the dispersion
		calculation. Blue bonds denote singlets and yellow bonds
		denote $m=0$ triplet bonds. Each covering represents the
		normalized reflection-projected state in
		Eq.~\eqref{eq:reflection_projected_orbit}.}
	\label{fig:cube_vb}
\end{figure*}

\section{Exact diagonalization and valence-bond states of the isolated cube}
\label{app:cube_vb}

We describe how we diagonalize the isolated cube and express
its low-lying eigenstates in a valence-bond (VB) basis.
Earlier VB treatments of the Heisenberg cube used singlet
and triplet coverings~\cite{iske1987elementary,MOUSTANIS199465}.

The isolated-cube Hamiltonian is
\begin{equation}
	H_{\rm cube}
	=
	J_1\sum_{\langle ij\rangle_{\rm edge}}
	\mathbf S_i\cdot\mathbf S_j ,
	\label{eq:cube_hamiltonian}
\end{equation}
where the sum runs over the twelve cube edges.

We exploit the $U(1)$ spin symmetry by working in the $M_z=0$
sector, which contains $\mathrm{C}_8^4=70$ spin-product basis states.
The cube Hamiltonian also commutes with the three mirror-reflection
operators $\hat{\sigma}_x$, $\hat{\sigma}_y$, and
$\hat{\sigma}_z$. We therefore decompose the $M_z=0$ Hilbert space
into mirror-parity sectors
$\boldsymbol{\eta}=(\eta_x,\eta_y,\eta_z)$, with
$\eta_\mu=\pm1$, and diagonalize the Hamiltonian independently
within each sector. Since all states discussed below are restricted
to $M_z=0$, we label each state by
$(S;\eta_x,\eta_y,\eta_z)$, where $S$ is the total spin. The ground state $G$ has quantum numbers
$(0;+,+,+)$, while $T_1$ has $(1;-,-,-)$.
The three spatially degenerate components of $T_2$ have
$(1;+,-,-)$, $(1;-,+,-)$, and $(1;-,-,+)$,
whereas those of $T_3$ have
$(1;+,+,-)$, $(1;+,-,+)$, and $(1;-,+,+)$.

To illustrate the wave functions,
we reexpress the singlet ground state and triplet eigenstates
in a VB representation~\cite{ANDERSON1973153}.
For sites $i<j$, we define the singlet bond $|s_{ij}\rangle$ and the
triplet bond $|t^0_{ij}\rangle$ with two-spin magnetization $m=0$ as
\begin{equation}
	\begin{aligned}
		|s_{ij}\rangle
		&=\frac{|\uparrow_i\downarrow_j\rangle
			-|\downarrow_i\uparrow_j\rangle}{\sqrt2},\\
		|t^0_{ij}\rangle
		&=\frac{|\uparrow_i\downarrow_j\rangle
			+|\downarrow_i\uparrow_j\rangle}{\sqrt2}.
	\end{aligned}
\end{equation}
To construct the real-space VB representations shown in
Fig.~\ref{fig:cube_vb}, we follow the Rumer
noncrossing principle~\cite{GDZPPN002508877} to eliminate
redundant singlet pairings. We enumerate all coverings that pair the
eight cube vertices into four disjoint bonds along cube edges or
face diagonals, and retain only those without intersecting bond
segments. This leaves 45 noncrossing coverings.

Let $\mathcal C_\nu$ denote the set of four bonds
in the $\nu$th covering. We define the corresponding
all-singlet and one-triplet valence-bond basis
states as
\begin{equation}
	\begin{aligned}
		|\phi_\nu^{\mathrm s}\rangle
		&=\bigotimes_{(ij)\in\mathcal C_\nu}|s_{ij}\rangle,\\
		|\phi_{\nu,b}^{\mathrm t}\rangle
		&=|t^0_{i_bj_b}\rangle\otimes
		\left(
		\bigotimes_{(ij)\in\mathcal C_\nu\setminus\{b\}}
		|s_{ij}\rangle
		\right).
	\end{aligned}
\end{equation}
Here, $b=(i_b,j_b)\in\mathcal C_\nu$ denotes the bond
whose singlet is replaced by an $m=0$ triplet.

These states have $(S,M_z)=(0,0)$ and $(1,0)$, respectively.
The 45 coverings generate $45\times4=180$ triplet excited
configurations. To determine the number of linearly independent
states, we expand these configurations in the 70-dimensional
$M_z=0$ spin-product basis and form the corresponding coefficient
matrices. Their ranks are 14 and 28 for the all-singlet and
triplet sets, respectively. These values agree with the
dimensions of the $S=0$ and $S=1$ sectors,
$\mathrm{C}_8^4-\mathrm{C}_8^3=14$ and
$\mathrm{C}_8^3-\mathrm{C}_8^2=28$, respectively.
Therefore, the two VB sets span the complete $S=0$ and $S=1$
subspaces within the $M_z=0$ sector.

The three mirror reflections generate the eight symmetry operations $I,\ \hat{\sigma}_x,\ \hat{\sigma}_y,\ \hat{\sigma}_z,\
\hat{\sigma}_x\hat{\sigma}_y,\
\hat{\sigma}_x\hat{\sigma}_z,\
\hat{\sigma}_y\hat{\sigma}_z,\
\hat{\sigma}_x\hat{\sigma}_y\hat{\sigma}_z$.
Applying these operations to each singlet covering and triplet excited
configuration, we group configurations that can be transformed into one
another into the same reflection orbit. In this way, the
45 singlet coverings and 180 triplet configurations are reduced
to 15 and 33 reflection orbits, respectively. In either set, let
$|\phi_r\rangle$ denote a representative of the $r$th orbit.

For a target state with mirror parities
$\boldsymbol\eta$, we construct the projector and normalized orbit state
\begin{equation}
	\begin{aligned}
		P_{\boldsymbol\eta}
		&=\frac18\prod_{\mu=x,y,z}(I+\eta_\mu\hat\sigma_\mu),\\
		|\Phi_r^{\boldsymbol\eta}\rangle
		&=\frac{P_{\boldsymbol\eta}|\phi_r\rangle}
		{\|P_{\boldsymbol\eta}|\phi_r\rangle\|},
	\end{aligned}
	\label{eq:reflection_projected_orbit}
\end{equation}
where $I$ is the identity operator and vanishing projections are
discarded. The reflections act on the complete bond configuration,
including the triplet bond, with the signs from singlet-bond
reorientation retained. The projected orbit states are generally
linearly dependent. By expanding them in the $M_z=0$ spin-product
basis and evaluating the corresponding matrix ranks, we obtain
7 linearly independent states in the ground-state sector
$\boldsymbol\eta_G=(+,+,+)$ and 4 in each triplet sector.
For the real-space VB representations shown in
Fig.~\ref{fig:cube_vb}, we use the $(-,-,-)$ component of
$T_1$, the $(+,-,-)$ component of $T_2$, and the $(+,+,-)$ component
of $T_3$.

To obtain the expansion coefficients in Fig.~\ref{fig:cube_vb}, we expand each ED eigenstate in the selected set of $d$ linearly independent projected VB states $\{|\Phi_{r_k}^{\boldsymbol\eta}\rangle\}_{k=1}^{d}$ as
\begin{equation}
	|\psi^{\mathrm{ED}}\rangle
	=\sum_{k=1}^{d}c_k|\Phi_{r_k}^{\boldsymbol\eta}\rangle .
	\label{eq:vb_reconstruction}
\end{equation}
Projecting Eq.~\eqref{eq:vb_reconstruction} onto the 70 orthonormal $M_z=0$ spin-product basis states yields an overdetermined linear system that uniquely determines $c_1,\ldots,c_d$ for a fixed basis choice and eigenvector phase, with residual norm below $10^{-14}$ for the ground state and all seven triplets considered here. Because the projected VB states are nonorthogonal, the numbers in Fig.~\ref{fig:cube_vb} represent expansion coefficients rather than orthogonal amplitudes; exact forms are shown for $T_1$ and $T_{2,1}$, and four-decimal values for $G$ and $T_{3,1}$.

\section{First-order perturbation theory for the triplon dispersions}
\label{app:triplon_pert}

At small $g=J_2/J_1$, we treat the inter-cube coupling $J_2$ as a perturbation to the isolated cubes~\cite{Cheng2022,chang2024magnon,PhysRevB.111.104426}. Labeling the $N_c=(L/2)^3$ cubic unit cells by their positions $\mathbf R$, we write the unperturbed ground state and the localized one-triplon excited state on cube $\mathbf R$ as
\begin{align}
	|\psi_g\rangle
	&=\bigotimes_{\mathbf R}|G;0,0\rangle_{\mathbf R}, \\
	|\psi_{e,\alpha}(\mathbf R)\rangle
	&=|T_{\lambda,\alpha};1,0\rangle_{\mathbf R}
	\bigotimes_{\mathbf R'\neq\mathbf R}|G;0,0\rangle_{\mathbf R'},
\end{align}
for each retained triplet manifold $T_\lambda$ with $\lambda=1,2,3$. Here we work in the $M_z=0$ sector, since the $M_z=\pm 1$ sectors are degenerate by $SU(2)$ symmetry, and use the mirror-parity eigenstates $|T_{\lambda,\alpha};1,0\rangle$ ($\alpha=1,\ldots,d_\lambda$) with parities $\eta_{\lambda\alpha,\mu}=\pm 1$ along $\mu=x,y,z$. Taking the Fourier transform gives the momentum-space excited state
\begin{equation}
	|\psi_{e,\alpha}^{\mathbf q}\rangle
	=\frac{1}{\sqrt{N_c}}\sum_{\mathbf R}
	e^{i\mathbf q\cdot\mathbf R}|\psi_{e,\alpha}(\mathbf R)\rangle.
\end{equation}
By mirror symmetry perpendicular to each inter-cube bond direction, distinct parity branches $\alpha\neq\alpha'$ of $T_2$ or $T_3$ do not mix to first order, so each branch has dispersion
\begin{equation}
	\omega_{\lambda,\alpha}^{(1)}(\mathbf q)
	=\langle\psi_{e,\alpha}^{\mathbf q}|H|\psi_{e,\alpha}^{\mathbf q}\rangle
	-\langle\psi_g|H|\psi_g\rangle.
	\label{eq:app_disp_diff}
\end{equation}

Because $|G;0,0\rangle$ is a spin singlet, $\langle G;0,0|\mathbf S_i|G;0,0\rangle=\mathbf 0$, so the inter-cube bonds vanish in $|\psi_g\rangle$ and $\langle\psi_g|H|\psi_g\rangle=N_c E_0$. In $\langle\psi_{e,\alpha}^{\mathbf q}|H|\psi_{e,\alpha}^{\mathbf q}\rangle$, the intra-cube sum gives $(N_c-1)E_0+E_\lambda$, which leaves $\Delta_\lambda=E_\lambda-E_0$ after subtracting $\langle\psi_g|H|\psi_g\rangle$. For the inter-cube sum, only nearest-neighbor cube displacements $\pm 2\hat{\mathbf e}_\mu$ contribute, where $\hat{\mathbf e}_\mu$ is the unit vector along $\mu=x,y,z$ and the microscopic lattice spacing is unity. Across the four shared-face bonds $\mathcal B_\mu$ linking local vertex $i$ on cube $\mathbf R$ to vertex $j$ on cube $\mathbf R+2\hat{\mathbf e}_\mu$, the transverse terms $S_i^+S_j^-$ and $S_i^-S_j^+$ vanish for $M_z=0$, leaving
\begin{equation}
	\langle\psi_{e,\alpha}(\mathbf R\!+\!2\hat{\mathbf e}_\mu)|H|\psi_{e,\alpha}(\mathbf R)\rangle
	=J_2\!\!\sum_{(i,j)\in\mathcal B_\mu}\!\!u_{\lambda\alpha,i}^{*}u_{\lambda\alpha,j},
	\label{eq:app_hopping}
\end{equation}
where $u_{\lambda\alpha,i}=\langle T_{\lambda,\alpha};1,0|S_i^z|G;0,0\rangle$. Since $|G;0,0\rangle$ is mirror-even and vertex $j$ on the $-\mu$ face is the mirror image of vertex $i$ on the $+\mu$ face, we have $u_{\lambda\alpha,j}=\eta_{\lambda\alpha,\mu}u_{\lambda\alpha,i}$. Cubic symmetry further requires $|u_{\lambda\alpha,i}|=|u_\lambda|$, so Eq.~\eqref{eq:app_hopping} evaluates to $\eta_{\lambda\alpha,\mu}j_\lambda$ with $j_\lambda=4J_2|u_\lambda|^2$. From Eq.~\eqref{eq:cube_transition_rate}, $\mathcal I_{G\rightarrow T_\lambda}=24d_\lambda|u_\lambda|^2$ with $(d_1,d_2,d_3)=(1,3,3)$, giving $j_\lambda=J_2\mathcal I_{G\rightarrow T_\lambda}/(6d_\lambda)$. Substituting this result and the equal $-2\hat{\mathbf e}_\mu$ contribution into Eq.~\eqref{eq:app_disp_diff} yields
\begin{equation}
	\omega_{\lambda,\alpha}^{(1)}(\mathbf q)
	=\Delta_\lambda+2j_\lambda\sum_{\mu=x,y,z}\eta_{\lambda\alpha,\mu}\cos(2q_\mu).
\end{equation}
Inserting the parities $(-,-,-)$ for $T_1$, $(+,-,-)$ for $T_{2,x}$, and $(-,+,+)$ for $T_{3,x}$ gives Eqs.~\eqref{eq:triplet_dispersion_1}--\eqref{eq:triplet_dispersion_3}.
\bibliography{main}

\end{document}